\RequirePackage{iftex}
\ifpTeX
  \documentclass[dvipdfmx,12pt]{article}
\else
  \documentclass[12pt]{article}
\fi
\usepackage{hyperref}
\usepackage{graphicx}
\usepackage{amsmath}
\usepackage{amssymb}
\usepackage{braket}
\usepackage{authblk}
\usepackage{mathrsfs}
\usepackage{slashed}
\usepackage{xcolor}
\usepackage{cite}
\usepackage{subcaption}
\usepackage{eso-pic}

\newcommand\AtPageUpperRight[1]{\AtPageUpperLeft{%
 \put(\LenToUnit{\paperwidth},\LenToUnit{0cm}){#1}%
 }}

\makeatletter
 
 \@addtoreset{equation}{section}
 \makeatother
\newcommand{\nn}{\nonumber}
\newcommand{\bs}{\boldsymbol}

\newcommand{\Xb}{{\bar{X}}}

\newcommand{\eb}{{\bar{e}}}

\newcommand{\e}{\epsilon}

\newcommand{\R}{{\mathbb R}}

\DeclareMathOperator{\diag}{diag}

\DeclareMathOperator{\Tr}{Tr}

\newcommand{\PRC}{{\mathcal P}_R}

\AddToShipoutPictureBG*{%
  \AtPageUpperRight{%
    \put(-150,-50){%
      \parbox{120pt}{\raggedleft \small KYUSHU-HET-400}
    }%
  }%
}

\title{Ihara Zeta Function as a Network of Harmonic Oscillators}
\author[1]{Yuma Furuta\thanks{furuta.yuma@phys.kyushu-u.ac.jp}}
\author[2]{So Matsuura\thanks{s.matsu@keio.jp}}
\affil[1]{Institute for Advanced Study, Kyushu University, Fukuoka 819-0395, Japan}
\affil[2]{Hiyoshi Department of Physics and Research and Education Center for Natural Sciences, Keio University, Yokohama, Kanagawa 223-8521, Japan}

\date{}

\usepackage[T1]{fontenc}
\usepackage{lmodern}
\usepackage{microtype}
\usepackage{booktabs}
\usepackage{tikz}
\usetikzlibrary{arrows.meta}
\hypersetup{colorlinks=true,linkcolor=blue,citecolor=blue,urlcolor=blue,
  pdftitle={Ihara Zeta Function as a Network of Harmonic Oscillators},
  pdfauthor={Yuma Furuta and So Matsuura}}
\newcommand{\N}{\mathbb N}
\newcommand{\C}{\mathbb C}
\newcommand{\Z}{\mathbb Z}
\newcommand{\qv}{\boldsymbol{q}}
\newcommand{\dd}{\mathrm{d}}
\newcommand{\F}{\mathcal F}
\newcommand{\Aut}{\operatorname{Aut}}

\newcommand{\coeff}[2]{\left[#1\right]#2}
\newcommand{\Knorm}{\widetilde K}
\newcommand{\knorm}{\widetilde k}
\newcommand{\Mu}{\mathsf M}
\newcommand{\Tvertex}{\mathcal V}
\newcommand{\Tedge}{\mathcal E}
\begin{document}

\maketitle

\vspace*{-1cm}
\begin{center}
{\bf Abstract}
\end{center}
We express the Ihara zeta function of a finite connected undirected graph as a network of harmonic oscillators. 
Two real oscillators reproduce the Ihara zeta function, whereas one real oscillator gives its square root. 
The basic building block is the Mehler kernel normalized by the ground-state wave function, and the vertices are integrated with the ground-state probability measure. 
We derive the corresponding vertex and edge tensors in the oscillator basis and
show that the absence of self-pairings of a half-edge excludes immediate
backtracking. We recover both the Hashimoto determinant formula and the
Euler product representation of the Ihara zeta function from the tensor network.
We recover Gaussian integrals of arbitrary products of Hermite polynomials
from the coefficients of the square root of the weighted Ihara zeta function.
We also extract thermal position correlation functions of the harmonic oscillator from the weighted Ihara zeta function.

\newpage
\tableofcontents
\newpage

\section{Introduction}\label{sec:introduction}

Graphs provide a common language for discrete structures in mathematics and
physics. In lattice field theory, they specify the sites on which fields are
defined and the links through which they interact. In statistical mechanics
and network theory, the same structures describe local interactions and global
connectivity. Graph zeta functions are useful in this context because they
encode cycles in an analytic function.

Graph zeta functions originated with Ihara \cite{Ihara:original}. 
Although the Ihara zeta function was originally introduced
to study discrete subgroups of $p$-adic linear groups, it was later pointed out that
its Euler product is taken over equivalence classes of primitive reduced
cycles in the corresponding quotient graphs \cite{MR607504, sunada1986functions}.
Since each step in a reduced cycle is a non-backtracking transition between oriented edges, its contribution can be read from powers of the edge adjacency matrix. 
This gives Hashimoto's determinant expression for the reciprocal zeta function~\cite{hashimoto1989zeta},
and the Ihara--Bass formula expresses the edge determinant in terms of the vertex adjacency and degree matrices \cite{bass1992ihara}.

Stark and Terras~\cite{stark1996zeta} introduced a multivariable edge zeta function
with a separate variable for each oriented edge. The exponent of each variable in a cycle's weight
records how often the cycle traverses that oriented edge.
Here we assign the same weight to both orientations of each edge.
Setting all edge weights equal recovers the ordinary Ihara zeta function.
The weights enter the edge determinant through the non-backtracking matrix. 
For the corresponding vertex determinant, Mizuno and Sato assumed that the product of the two weights on each edge was constant across the graph \cite{mizuno2004weighted}. Watanabe and Fukumizu removed this restriction \cite{watanabe2011loopy}, and the
determinant approach has since been extended to generalized weighted zeta functions on finite directed graphs with parallel arcs and
loops~\cite{ishikawa2026ihara}.

In a series of studies, gauge theories on general graphs were constructed by
generalizing the Kazakov--Migdal (KM) model
\cite{kazakov1993induced,Matsuura:2022dzl,Matsuura:2022ner}.
These models have unitary matrices on the edges and scalar fields on the
vertices. By appropriately choosing the scalar masses, the integration over
the scalar fields gives a graph zeta function weighted by the unitary
matrices. In the fundamental Kazakov--Migdal (FKM) model, the scalar fields
transform in the fundamental representation, and the resulting effective
action is expressed as a sum of Wilson loops
\cite{Matsuura:2023ova,Matsuura-Ohta:duality}. This relation has made it
possible to investigate the phase structure and dualities of the gauge
theory by using properties of graph zeta functions. Fermionic models whose
partition functions are given by inverse graph zeta functions have also
been constructed \cite{matsuura2025fermions}%
\footnote{
  See \cite{KonnoSato2012} for relations between graph zeta functions and the evolution operators of quantum walks.
}.

The Gaussian integral underlying these results suggests another
interpretation. The quadratic form associated with an edge has the same
structure as the Euclidean propagator of a harmonic oscillator. On a cycle
graph, the composition of these propagators gives a thermal trace. The
question is how this observation extends to a graph with branching vertices,
and what quantum mechanical information is contained in the resulting graph
zeta function.

In our work on the functional equations of the weighted Ihara zeta function~\cite{FurutaMatsuura2026},
we expressed this function for simple graphs as an integral of normalized Mehler kernels.
Here we use the oscillator eigenstates to describe
how these kernels are joined at branching vertices. We divide each Mehler
kernel by the ground-state wave functions at its endpoints and use the
ground-state probability measure at each vertex. The normalized kernel
preserves the constant function and satisfies a semigroup law. Consequently,
a leaf can be removed without changing the graph integral, and a chain of
degree-two vertices can be replaced by a single propagation
kernel. For a general graph, the branching vertices specify the way in which
the oscillator amplitudes are sewn together.

Expanding the kernels in oscillator eigenfunctions gives a tensor network.
For one real oscillator, the entries of the vertex tensor are Gaussian integrals of products of Hermite polynomials. 
Azor, Gillis and Victor~\cite{AzorGillisVictor1982} showed that,
up to normalization, these integrals count \emph{pure matches}.
Given a set of distinguishable objects partitioned into $d$ subsets,
a pure match is a complete pairing in which the two objects in each pair belong to different subsets. We recover this rule directly from the generating function of the vertex tensor. 
We draw $n$ auxiliary lines, called \emph{strands}, along each edge of occupation $n$
(see Sec.~\ref{subsec:strandpairings} for the precise definition).
At each vertex, the strand endpoints on each half-edge constitute one such subset. 
A pure match then excludes immediate backtracking, including at the closing step of a cycle.

For two independent real oscillators, the contraction gives the inverse
Hashimoto determinant. Combining the two oscillators into circular modes
orients the strands. Following them through the network yields reduced
cycles, whose symmetry factors account for the Euler product.

The use of heat kernels in the study of graph zeta functions has important
precedents. For example, Chinta, Jorgenson and Karlsson derived determinant
formulas from heat kernels of the graph Laplacian
\cite{ChintaJorgensonKarlsson2013}.
A statistical interpretation of the Ihara Euler product in terms of Bose occupation numbers was discussed by Wang and Hancock~\cite{WangHancock2024}.
Camia and Lis \cite{CamiaLis2017} studied a Poisson ensemble of non-backtracking loops. 
They obtained a local Gibbs weight for the edge occupations and identified the partition function of the loop ensemble with the square root of the weighted Ihara zeta function.
We show that the pure matches counted by the oscillator vertex tensor also give the local multiplicity in the Gibbs weight of Camia and Lis.
Thus the oscillator expansion and the loop-soup expansion agree for each configuration of edge occupations.

We then ask what information about the oscillator can be extracted from the weighted Ihara zeta function. 
We recover local Hermite overlaps and thermal position correlation functions
from the edge-weight expansion of $\zeta_\Gamma(\qv)^{1/2}$.
Fan graphs isolate arbitrary local overlaps. On a cycle, each added edge
inserts a pair of position operators at first order in its weight.
Higher powers of a single edge weight give access to higher moments
of the position operators at the two endpoints.
When added edges meet at a new vertex off the cycle, integration over
that vertex couples the insertions through a local Hermite overlap.

The organization of this paper is as follows. In Sec.~\ref{sec:ihara}, we
introduce our notation and review the weighted Ihara zeta function and its
determinant expressions. In Sec.~\ref{sec:kernel}, we derive its Mehler
kernel representation, keeping the Gaussian normalization factors explicit.
In Sec.~\ref{sec:tensors}, we construct the vertex and edge tensors and
recover the determinant and Euler product. In Sec.~\ref{sec:observables},
we extract Hermite overlaps and thermal correlation functions from weighted
graph zeta functions. Section~\ref{sec:conclusion} is devoted to the
conclusion and discussions. Appendix~\ref{app:bass} gives a derivation of
the scalar weighted determinant formula. In Appendix~\ref{app:functional},
we explain how a rescaling of the normalized kernel is related to the
functional equation for regular graphs.

\section{Ihara Zeta Function}\label{sec:ihara}

\subsection{Notations in graph theory}

Let $\Gamma=(V,E)$ be a finite connected undirected graph, allowing
\emph{multiple edges}, namely distinct edges with the same unordered pair
of endpoints, and \emph{loops}, namely edges whose endpoints coincide.
Edges are distinguished even when their endpoints agree. We denote
the numbers of vertices and edges by $n_V\equiv |V|$ and $n_E\equiv |E|$, respectively.
We allow the graph consisting of a single vertex and no edges. For each
undirected edge, we choose a reference direction and denote its source and
target by $s(e)$ and $t(e)$. The set of directed edges or \emph{arcs} is
\begin{equation}
 E_D\equiv \{e_1,\ldots,e_{n_E},\eb_1,\ldots,\eb_{n_E}\}.
\end{equation}
The inverse arc is denoted by $\eb\equiv e^{-1}$.
The arcs $e$ and $\eb$ are distinct even for a loop.
A product over $E$ counts each undirected edge once. A product over
$E_D$ counts both directions. The choice of reference directions does not
affect any of the scalar quantities below.

Each edge $e$ has two distinct \emph{half-edges} $h_{e,s}$ and $h_{e,t}$,
incident on $s(e)$ and $t(e)$, respectively, even for a loop. 
Let $H_v$
be the set of half-edges incident on $v$, and let $e(h)$ be the edge containing $h$. 
The \emph{degree} of the vertex $v$ is given by 
\begin{align}
  d_v\equiv \deg\, v = |H_v|, 
\end{align}
so a loop contributes two to the degree.

A \emph{path} of length $\ell$ is a sequence $P=(a_1,\ldots,a_\ell)$ of arcs in
$E_D$ such that $t(a_i)=s(a_{i+1})$ for $1\leq i<\ell$. 
When $t(a_\ell)=s(a_1)$, the path is called a \emph{cycle}.
The cycle may revisit vertices and edges and need not be a simple polygon. 
A \emph{backtracking} occurs when $a_{i+1}=\bar a_i$. 
For a cycle, $a_\ell$ is called a \emph{tail} when $a_1 = \bar{a}_{\ell}$. 
A \emph{reduced cycle} means a cycle with no backtracking and no tail.
A loop is a reduced cycle of length one, and two distinct parallel edges give a reduced cycle of length two.
A reduced cycle is
\emph{primitive} if it is not a positive power of a shorter cycle.

Two cycles are equivalent if they differ by a cyclic permutation of their arc sequences. We denote an equivalence class by $[C]$. 
We write
$\PRC$ for the set of equivalence classes of primitive reduced cycles.
The inverse cycle $C^{-1}\equiv (\bar a_\ell,\ldots,\bar a_1)$ is counted
separately from $C$; reversal is not part of the equivalence relation.

The vertex adjacency matrix $A$ and degree matrix $D$ are defined as
\begin{equation}
 A_{vv'}\equiv \sum_{e\in E}
 \left(\delta_{v,s(e)}\delta_{v',t(e)}
 +\delta_{v,t(e)}\delta_{v',s(e)}\right),\qquad
 D_{vv'}\equiv d_v\delta_{vv'}.
\end{equation}
Thus $A_{vv'}$ counts edges between distinct vertices, while $A_{vv}$
is twice the number of loops at $v$, and $d_v=\sum_{v'}A_{vv'}$.
We also introduce the $2n_E\times2n_E$ non-backtracking edge adjacency
matrix as
\begin{equation}\label{eq:W}
 W_{ab}\equiv \begin{cases}
 1,&t(a)=s(b),\quad b\ne\bar a,\\
 0,&\text{otherwise},
 \end{cases}\qquad a,b\in E_D.
\end{equation}

\subsection{Euler product and the edge expression of the Ihara zeta function}

We assign a scalar weight $q_e$ to each undirected edge and set
$q_{\eb}=q_e$. The symmetry of the two directional weights is an assumption
throughout this paper. For a cycle $C=(a_1,\ldots,a_\ell)$, let
\begin{equation}
 w(C)\equiv \prod_{i=1}^{\ell}q_{a_i}.
\end{equation}
The scalar weighted Ihara zeta function is defined by
\begin{equation}\label{eq:euler}
 \zeta_\Gamma(\qv) \equiv \prod_{[C]\in\PRC}\frac{1}{1-w(C)}.
\end{equation}
Here $\qv\equiv \{q_e\}_{e\in E}$. For equal weights $q_e=q$, we write
$\zeta_\Gamma(\qv)\equiv \zeta_\Gamma(q)$ and $w(C)=q^{\ell(C)}$.

Let $Q\equiv \diag(q_a)_{a\in E_D}$ and define
\begin{equation}\label{eq:weightedW}
 W(\qv)\equiv WQ. 
\end{equation}
Then the Ihara zeta function can be expressed as \cite{stark1996zeta}
\begin{equation}\label{eq:hashimoto}
 \zeta_\Gamma(\qv)=\det\left(I_{2n_E}-WQ\right)^{-1}.
\end{equation}
Indeed, the trace of $(WQ)^r$ counts cyclically non-backtracking
cycles of length $r$ with a marked arc, including their scalar
weights. A primitive cycle of length $\ell$ traversed $k$ times has
$\ell$, rather than $k\ell$, distinct marked arc sequences. Thus
\begin{align}\label{eq:logzeta}
 -\log\det(I-WQ)
 =\sum_{r=1}^{\infty}\frac{1}{r}\Tr(WQ)^r 
 =\sum_{[C]\in\PRC}\sum_{k=1}^{\infty}\frac{w(C)^k}{k}
 =-\sum_{[C]\in\PRC}\log(1-w(C)),
\end{align}
which proves \eqref{eq:hashimoto} in the absolute convergence domain
and as a formal power series. A sufficient domain for complex weights is
$\rho(W|Q|)<1$, where $\rho$ denotes the spectral radius. The determinant
then supplies a rational continuation of the Euler product.

\subsection{The vertex determinant}

For equal weights, the Ihara--Bass formula reads
\cite{Ihara:original,hashimoto1989zeta,bass1992ihara}
\begin{equation}\label{eq:bass}
 \zeta_\Gamma(q)^{-1}
 =(1-q^2)^{n_E-n_V}\det\Delta(q),\qquad
 \Delta(q)\equiv I_{n_V}-qA+q^2(D-I_{n_V}).
\end{equation}
In particular, if $\Gamma$ is a tree, 
\eqref{eq:bass} gives $\det\Delta(q)=1-q^2$ 
since $\zeta_\Gamma(q)=1$ and $n_E-n_V=-1$. 
This includes the single-vertex graph,
for which the determinant on the arc space is $1$ by the
empty-determinant convention.

For later use, we state the scalar weighted version. We define a symmetric
$n_V\times n_V$ matrix $\Mu(\qv)$ by
\begin{align}\label{eq:Mu}
  \Mu(\qv)_{vv'} &\equiv
  \delta_{vv'}
  \left(
    1+\sum_{h\in H_v}\frac{q_{e(h)}^2}{1-q_{e(h)}^2}
 -2\sum_{\substack{e\in E\\s(e)=t(e)=v}}\frac{q_e}{1-q_e^2}
  \right)
  -
  \left(1 - \delta_{vv'}\right)
  \sum_{\substack{e\in E\\\{s(e),t(e)\}=\{v,v'\}}}
    \frac{q_e}{1-q_e^2}.
\end{align}
Then
\begin{equation}\label{eq:weightedbass}
 \det(I-WQ)=\prod_{e\in E}(1-q_e^2)\det\Mu(\qv).
\end{equation}
A derivation is given in Appendix~\ref{app:bass}. The scalar weighted
formula belongs to the general framework of weighted graph zeta
functions\cite{stark1996zeta,sato2006weighted}. When $q_e=q$, we have
\begin{equation}\label{eq:Muuniform}
 \Mu(q)=\frac{\Delta(q)}{1-q^2},
\end{equation}
and \eqref{eq:weightedbass} reduces to \eqref{eq:bass}.

\section{Ihara Zeta Function as a Network of Harmonic Oscillators}
\label{sec:kernel}

\subsection{Harmonic oscillator and the Mehler kernel}

We first review the harmonic oscillator in one real dimension. We set
$\hbar=m=\omega=1$ and introduce the creation and annihilation operators
satisfying 
\begin{align}
 [\hat{a},\hat{a}^\dagger]=1.
\end{align}
Then the Hamiltonian of the harmonic oscillator is given by 
\begin{align}
 \hat H\equiv \hat n+\frac12 
 = \frac12\left(\hat p^2+\hat x^2\right)
\end{align}
where 
\begin{equation}
 \hat n\equiv \hat{a}^\dagger\, \hat{a}, \qquad
 \hat x\equiv \frac{\hat{a}+\hat{a}^\dagger}{\sqrt2},\qquad
 \hat p\equiv \frac{\hat{a}-\hat{a}^\dagger}{i\sqrt2}.
\end{equation}
We use the shifted Hamiltonian $\hat n$ for propagation in the following. 
Removing the zero-point energy makes the vacuum eigenvalue of the transfer operator equal to one. 
For $t>0$, we write $q\equiv e^{-t}$, so that the transfer
operator is $q^{\hat n}$.

The normalized eigenfunctions are given by
\begin{equation}\label{eq:hermitepsi}
 \psi_n(x)\equiv \braket{x|n}
 =\frac{e^{-x^2/2}}{\pi^{1/4}\sqrt{2^n n!}}H_n(x),
 \qquad n\in\N_0,
\end{equation}
where the Hermite polynomials are specified by
\begin{equation}\label{eq:hermitegen}
 e^{-u^2+2ux}\equiv \sum_{n=0}^{\infty}H_n(x)\frac{u^n}{n!}.
\end{equation}
The spectral expansion gives the Mehler kernel
\begin{align}\label{eq:mehlerreal}
 k_q(x,y)&\equiv \braket{x|q^{\hat n}|y}
 =\sum_{n=0}^{\infty}q^n\psi_n(x)\psi_n(y)\nn\\
 &=\frac{1}{\sqrt{\pi(1-q^2)}}
 \exp\left[-\frac{1+q^2}{2(1-q^2)}(x^2+y^2)
 +\frac{2q}{1-q^2}xy\right].
\end{align}

The Ihara zeta function will require two independent real oscillators.
Let $X\equiv x+iy\in\C$ and
\begin{equation}\label{eq:complexosc}
 \hat N\equiv \hat{c}^\dagger\, \hat{c}+\hat{d}^\dagger\, \hat{d},\qquad
 [\hat{c},\hat{c}^\dagger]=[\hat{d},\hat{d}^\dagger]=1,
\end{equation}
with all mixed commutators vanishing. The coordinate Hilbert space is
$L^2(\C,\dd^2X)$, with $\dd^2X\equiv \dd x\,\dd y$. Its ground-state
wave function is
\begin{align}\label{eq:psizero}
 \Psi_0(X)&=\frac{e^{-|X|^2/2}}{\pi^{1/2}},
\end{align}
and the Mehler kernel is
\begin{align}
 K_q(X,Y)&\equiv \braket{X|q^{\hat N}|Y}\nn\\
 &=\frac{1}{\pi(1-q^2)}
 \exp\left[-\frac{1+q^2}{2(1-q^2)}(|X|^2+|Y|^2)
 +\frac{q}{1-q^2}(\Xb Y+\bar Y X)\right].
 \label{eq:mehlercomplex}
\end{align}
In particular, $\Tr q^{\hat N}=(1-q)^{-2}$, while
$\Tr q^{\hat n}=(1-q)^{-1}$ for one real oscillator.

\subsection{Ground-state normalization and local sewing}

We introduce the probability measures
\begin{equation}\label{eq:measures}
 \dd\nu(x)\equiv \psi_0(x)^2\,\dd x
 =\frac{e^{-x^2}}{\sqrt\pi}\,\dd x,\qquad
 \dd\mu(X)\equiv \Psi_0(X)^2\,\dd^2X
 =\frac{e^{-|X|^2}}{\pi}\,\dd^2X,
\end{equation}
and the normalized kernels
\begin{equation}\label{eq:normalizedkernels}
 \knorm_q(x,y)\equiv \frac{k_q(x,y)}{\psi_0(x)\psi_0(y)},\qquad
 \Knorm_q(X,Y)\equiv \frac{K_q(X,Y)}{\Psi_0(X)\Psi_0(Y)}.
\end{equation}
For two real oscillators this gives
\begin{equation}\label{eq:normmehler}
 \Knorm_q(X,Y)=\frac{1}{1-q^2}
 \exp\left[-\frac{q^2}{1-q^2}(|X|^2+|Y|^2)
 +\frac{q}{1-q^2}(\Xb Y+\bar Y X)\right].
\end{equation}
Since $q^{\hat N}\ket0=\ket0$, the normalized kernel satisfies
\begin{equation}\label{eq:markov}
 \int_\C\dd\mu(Y)\,\Knorm_q(X,Y)=1.
\end{equation}
For completeness, its integrand can be written as
\begin{equation}\label{eq:markovgaussian}
 \dd\mu(Y)\,\Knorm_q(X,Y)
 =\frac{\dd^2Y}{\pi(1-q^2)}
   \exp\left[-\frac{|Y-qX|^2}{1-q^2}\right],
\end{equation}
which directly proves \eqref{eq:markov}. The measure factor at an
intermediate vertex also cancels the ground-state denominators, so
\begin{equation}\label{eq:semigroup}
 \int_\C\dd\mu(Y)\,\Knorm_{q_1}(X,Y)\,\Knorm_{q_2}(Y,Z)
 =\Knorm_{q_1q_2}(X,Z).
\end{equation}
The same identities hold for $\knorm$ and $\nu$ in one real dimension.

It is useful to define
\begin{equation}\label{eq:fn}
 f_n(x)\equiv \frac{\psi_n(x)}{\psi_0(x)}
 =\frac{H_n(x)}{\sqrt{2^n n!}},\qquad
 \int\dd\nu\,f_nf_m=\delta_{nm},\qquad f_0=1.
\end{equation}
Then
\begin{equation}\label{eq:normspectral}
 \knorm_q(x,y)=\sum_{n=0}^{\infty}q^nf_n(x)f_n(y).
\end{equation}

\subsection{The scalar Gaussian integral}

We now relate the oscillator kernels to the Gaussian integral appearing
in the FKM model. We first take equal edge weights and retain only one
complex scalar field at each vertex, with all gauge link variables set to
the identity. In the normalization used here,
\begin{align}\label{eq:scalarZ}
 Z_{\mathrm{sc}}(q)
 &\equiv \int\prod_{v\in V}\dd^2\Phi_v\,e^{-S_{\mathrm{sc}}}
\end{align}
with
\begin{align}
 S_{\mathrm{sc}}
 &\equiv \sum_{v\in V}\{1+q^2(d_v-1)\}|\Phi_v|^2
 -q\sum_{e\in E}
 \left(\bar\Phi_{s(e)}\Phi_{t(e)}
 +\bar\Phi_{t(e)}\Phi_{s(e)}\right).
 \label{eq:scalarS}
\end{align}
This is the scalar quadratic form underlying the FKM construction
\cite{Matsuura:2023ova,Matsuura-Ohta:duality}; no Haar integration is
performed in the present paper. Factors multiplying the action have been
absorbed into the field normalization. 
For $0\leq q<1$ with $\Delta(q)$ positive definite, Gaussian integration
and the Ihara--Bass formula \eqref{eq:bass} give
\begin{equation}\label{eq:scalarGaussian}
 Z_{\mathrm{sc}}(q)=\pi^{n_V}\det\Delta(q)^{-1}
 =\pi^{n_V}(1-q^2)^{n_E-n_V}\zeta_\Gamma(q).
\end{equation}
We note that the factor
$(1-q^2)^{n_E-n_V}$ is generally $q$ dependent and cannot be absorbed
into a constant normalization.

To factorize the action into edge kernels, we rescale the scalars as 
\begin{equation}\label{eq:rescalePhi}
 \Phi_v\equiv \frac{X_v}{\sqrt{1-q^2}}.
\end{equation}
Using $\sum_{e\ni v}1=d_v$, where the sum counts each edge with its
incidence multiplicity at $v$ (in particular, a loop is counted twice), we find
\begin{equation}
 \frac{d_v(1+q^2)}{2(1-q^2)}-\frac{d_v-2}{2}
 =\frac{1+q^2(d_v-1)}{1-q^2}.
\end{equation}
The first term is supplied by the endpoint Gaussians of the $d_v$
incident Mehler kernels and the second term is the vertex correction.
Including the edge prefactors and the Jacobian gives
\begin{equation}\label{eq:scalarfactorized}
 Z_{\mathrm{sc}}(q)
 =\pi^{n_E}(1-q^2)^{n_E-n_V}
 \int\prod_v\dd^2X_v\,
 \exp\left[\frac12\sum_v(d_v-2)|X_v|^2\right]
 \prod_{e\in E}K_q(X_{s(e)},X_{t(e)}).
\end{equation}
Comparing Eqs.~\eqref{eq:scalarGaussian} and
\eqref{eq:scalarfactorized}, we obtain
\begin{equation}\label{eq:unnormalizedgraph}
 \zeta_\Gamma(q)
 =\pi^{n_E-n_V}\int\prod_v\dd^2X_v\,
 e^{\frac12\sum_v(d_v-2)|X_v|^2}
 \prod_{e\in E}K_q(X_{s(e)},X_{t(e)}).
\end{equation}

\subsection{The normalized kernel representation}

In \eqref{eq:unnormalizedgraph}, we replace every kernel by
$K_q(X,Y)=\Psi_0(X)\Psi_0(Y)\Knorm_q(X,Y)$. At a vertex of degree
$d_v$, the endpoint wave functions contribute $\Psi_0(X_v)^{d_v}$.
Together with the vertex correction, they satisfy
\begin{equation}
 e^{(d_v-2)|X_v|^2/2}\,\Psi_0(X_v)^{d_v}
 =\pi^{-d_v/2}\,e^{-|X_v|^2}.
\end{equation}
Since $\sum_vd_v=2n_E$, all factors of $\pi$ combine into the
probability measures of \eqref{eq:measures}. We thus obtain
\begin{equation}\label{eq:mainkernel}
 \zeta_\Gamma(q)=\int\prod_{v\in V}\dd\mu(X_v)
 \prod_{e\in E}\Knorm_q(X_{s(e)},X_{t(e)}).
\end{equation}
The degree dependence has been incorporated into the sewing with the
ground-state measure. No additional vertex factor is needed in this
normalized representation.

The result extends to independent edge weights:
\begin{equation}\label{eq:weightedkernel}
 \zeta_\Gamma(\qv)=\int\prod_{v\in V}\dd\mu(X_v)
 \prod_{e\in E}\Knorm_{q_e}(X_{s(e)},X_{t(e)}).
\end{equation}
For simple graphs, Eq.~(A.2) of Ref.~\cite{FurutaMatsuura2026} gives the
kernel product with its vertex measures, and Eq.~(5.7) evaluates its integral.
With our half-edge convention, substitution of \eqref{eq:normmehler} gives
\begin{align}\label{eq:kernelGaussian}
 \int\prod_v\dd\mu(X_v)\prod_e\Knorm_{q_e}
 &=\prod_e(1-q_e^2)^{-1}
 \int\prod_v\frac{\dd^2X_v}{\pi}
 \exp\left[-\sum_{v,v'}\bar X_v\Mu_{vv'}(\qv)X_{v'}\right]\nn\\
 &=\prod_e(1-q_e^2)^{-1}\det\Mu(\qv)^{-1}.
\end{align}
Equation~\eqref{eq:weightedbass} then proves
\eqref{eq:weightedkernel}.
We note that these integral identities hold for $0\leq q_e<1$ with $\Mu(\qv)>0$.
Their equality to the Euler product is understood in the common absolute convergence domain, for example when in addition $\rho(WQ)<1$. 
Outside an integral convergence domain, it is the determinant expression, rather than a divergent Gaussian integral, that
defines the continuation.

The two real coordinates of $X$ factorize. Consequently, the graph
integral for one real oscillator is
\begin{equation}\label{eq:Fgraph}
 \F_\Gamma(\qv)
 \equiv\int\prod_{v\in V}\dd\nu(x_v)
 \prod_{e\in E}\knorm_{q_e}(x_{s(e)},x_{t(e)})
 =\zeta_\Gamma(\qv)^{1/2}.
\end{equation}
The square root is fixed by $\F_\Gamma(\boldsymbol0)=1$ and is positive
in the real Gaussian domain connected to the origin. Thus one real
oscillator gives the square root, and two independent real oscillators
give the usual Ihara zeta function. More generally, $r$ independent real
oscillators give $\zeta_\Gamma^{r/2}$.

\subsection{Trees, paths and cycle graphs}
\label{subsec:treespaths}

The local identities of Sec.~3.2 have immediate graph interpretations.
If $v$ is a leaf joined to $w$, its integral is
\begin{equation}
 \int\dd\mu(X_v)\,\Knorm_{q_e}(X_v,X_w)=1.
\end{equation}
Removing leaves successively shows that every tree has graph integral
one. For the graph with a single vertex, the same conclusion follows
from $\int\dd\mu=1$. This reproduces the empty Euler product without
using the determinant formula.

Let $v$ be a degree-two vertex incident on two distinct edges $(u,v)$
and $(v,w)$ of weights $q_1$ and $q_2$, respectively. By the semigroup
property \eqref{eq:semigroup}, integration over $X_v$ gives
\begin{equation}
 \int\dd\mu(X_v)\,\Knorm_{q_1}(X_u,X_v)\,\Knorm_{q_2}(X_v,X_w)
 =\Knorm_{q_1q_2}(X_u,X_w).
\end{equation}
Thus we can remove $v$ and replace the two edges by a single edge
of weight $q_1q_2$ joining $u$ and $w$ without changing the graph integral.
If $u=w$, the resulting edge is a loop.
Repeating this step along a chain of degree-two vertices gives a single
edge whose weight is the product of the original edge weights.
In time variables, the propagation times add.

For a cycle graph $C_L$, with $L\geq1$, where $C_1$ is a single loop
and $C_2$ consists of two vertices joined by two parallel edges, let
$Q_C\equiv \prod_{e\in C_L}q_e$. Successive sewing gives
\begin{equation}\label{eq:cycletrace}
 \zeta_{C_L}(\qv)
 =\int\dd\mu(X)\,\Knorm_{Q_C}(X,X)
 =\Tr Q_C^{\hat N}
 =\frac{1}{(1-Q_C)^2}.
\end{equation}
The two primitive classes are the two orientations of the cycle.
For one real oscillator, $\F_{C_L}=(1-Q_C)^{-1}$.
If $q_e=e^{-t_e}$, this is the thermal trace of the shifted oscillator
with total Euclidean time $T\equiv \sum_et_e$. For a branching graph, the
same construction is a sewn Euclidean amplitude. It does not by
itself specify a Hamiltonian for interacting oscillators placed on the
vertices of $\Gamma$.

\subsection{Relation to the non-backtracking loop soup}
\label{subsec:loopsoup}

The one-oscillator integral \eqref{eq:Fgraph} has a probabilistic interpretation. 
For comparison with Camia and Lis \cite{CamiaLis2017}, let us consider a finite connected simple graph without leaves, with $0<q_e<1$ in the common convergence domain of Sec.~\ref{sec:kernel}.
In their terminology, a loop $\ell$ is a reduced cycle taken up to
cyclic shifts and reversal.
A \emph{loop soup} $\mathcal L$ is a random multiset of such loops
defined as follows.
For each loop $\ell$, let $k_\ell$ denote 
the multiplicity of 
$\ell$ in $\mathcal L$.
If $\ell$ is an $r$-fold repetition of a primitive cycle $C$,
then $k_\ell$ follows a Poisson distribution with mean
\[
 \mu(\ell)\equiv \frac{w(C)^r}{r}.
\]
The random variables $k_\ell$ are mutually independent.

Each configuration $\mathcal L$ is specified by its multiplicities $\{k_\ell\}$.
Summing the unnormalized weights over all configurations gives
\begin{align}\label{eq:Zloop}
 Z_{\rm loop}(\qv)
 &\equiv \sum_{\mathcal L}\prod_\ell\frac{\mu(\ell)^{k_\ell}}{k_\ell!}
 =\prod_\ell\sum_{k=0}^{\infty}\frac{\mu(\ell)^k}{k!}\nn\\
 &=\exp\!\left(\sum_\ell\mu(\ell)\right)
 =\zeta_\Gamma(\qv)^{1/2}=\F_\Gamma(\qv).
\end{align}
Indeed, the two orientations of each primitive cycle have the same
weight in \eqref{eq:logzeta}, whereas the loop soup identifies them
\cite{CamiaLis2017}. The last equality follows from \eqref{eq:Fgraph}.
Thus, for a single real oscillator species, our harmonic oscillator
network and the non-backtracking loop soup of Camia and Lis have the
same partition function.

Let $n_e(\ell)$ be the number of times $\ell$ traverses $e$ in either direction.
Then the \emph{edge occupation number} of the loop soup is defined by
\begin{align}
 N_{\mathcal L}(e) \equiv \sum_{\ell} k_\ell\,n_e(\ell),
\end{align}
where the sum runs over reduced cycles modulo cyclic shifts and reversal.
Using the identity \eqref{eq:Zloop}, 
replacing $q_e$ by $q_e z_e$ multiplies the
unnormalized weight of $\mathcal L$
by $z_e^{N_{\mathcal L}(e)}$. Applying this substitution to all edges
gives the joint probability generating function
\begin{align}\label{eq:occupationPGF}
 \mathbb E_{\qv}\!\left[\prod_{e\in E}z_e^{N_{\mathcal L}(e)}\right]
 =\frac{\F_\Gamma(\{q_ez_e\}_{e\in E})}{\F_\Gamma(\qv)},
 \qquad 0\leq z_e\leq1 .
\end{align}
Thus the coefficients in the edge-weight expansion of the oscillator
network partition function $\F_\Gamma(\qv)$ determine the joint distribution
of edge occupations in the loop soup. If $a_{\boldsymbol n}$ is the
coefficient of $\prod_e q_e^{n_e}$, the probability of the occupation
vector $\boldsymbol n$ is $a_{\boldsymbol n}\prod_e q_e^{n_e}/\F_\Gamma(\qv)$.

The edge occupations alone do not determine the number of loops.
For example, two copies of a primitive cycle $C$ and a single loop $C^2$
give the same edge occupations. 
As an application of the correspondence
between the loop soup and the oscillator network, 
we can compute the distribution of the number of loops at fixed edge occupations.
Let $K_{\mathcal L}\equiv \sum_\ell k_\ell$ 
denote the number of loops in the soup, counted with multiplicity. 
For example, $\mathcal L=\{C,C\}$ and $\mathcal L=\{C^2\}$ give  $K_{\mathcal L}=2$ and $K_{\mathcal L}=1$, respectively. 
We also write $\boldsymbol N_{\mathcal L}\equiv (N_{\mathcal L}(e))_{e\in E}$.
Writing $[\boldsymbol z^{\boldsymbol n}]$ for coefficient extraction, we
obtain the conditional probability generating function for any occupation
vector $\boldsymbol n$ of positive probability,
\begin{align}\label{eq:loopCountPGF}
 \mathbb E_{\qv}\!\left[s^{K_{\mathcal L}}\mid
       \boldsymbol N_{\mathcal L}=\boldsymbol n\right]
 =\frac{[\boldsymbol z^{\boldsymbol n}]\,
             \F_\Gamma(\boldsymbol z)^s}
        {[\boldsymbol z^{\boldsymbol n}]\,
             \F_\Gamma(\boldsymbol z)},
 \qquad
 \boldsymbol z^{\boldsymbol n}\equiv \prod_{e\in E}z_e^{n_e}.
\end{align}
The coefficient of $s^k$ on the right-hand side is the probability of
exactly $k$ loops given the edge occupations $\boldsymbol n$.
In the Poisson ensemble of Camia and Lis~\cite{CamiaLis2017}, assigning
a factor $s$ to each loop multiplies the weight of a configuration by
$s^{K_{\mathcal L}}$ and changes the partition function to
$\exp(s\sum_\ell\mu(\ell))=\F_\Gamma(\qv)^s$. Taking the ratio of the
terms with occupations $\boldsymbol n$ at $s$ and at $s=1$ cancels the
common factor $\prod_e q_e^{n_e}$ and gives \eqref{eq:loopCountPGF}.

Our oscillator representation gives $s$ a physical interpretation.
For a positive integer $s$, $\F_\Gamma^s$ is the partition function of
$s$ independent real oscillator species with the same edge weights.
Each loop can independently carry any one of the $s$ species, regardless
of how many times it winds around a primitive cycle. Thus the two
configurations above acquire factors $s^2$ and $s$, respectively, even
though the total occupation of each edge is the same.

In Sec.~\ref{subsec:strandpairings} we use the oscillator basis to
compare the local weights at fixed edge occupations.

\section{Tensor Representation and Cycle Combinatorics}
\label{sec:tensors}

\subsection{Vertex and edge tensors in the oscillator basis}

We first consider one real oscillator and assign a Fock space to each
half-edge. 
Let us assign a nonnegative integer $m_h$ to each half-edge $h$. Inserting
\eqref{eq:normspectral} into \eqref{eq:Fgraph} gives the contraction
\begin{equation}\label{eq:realTN}
 \F_\Gamma(\qv)=
 \sum_{\{m_h\geq0\}}
 \left(\prod_{e\in E}\Tedge^e_{m_{h_{e,s}}\,m_{h_{e,t}}}\right)
 \left(\prod_{v\in V}\Tvertex^{(d_v)}_{\{m_h:h\in H_v\}}\right),
\end{equation}
where the vertex and edge tensors are given by
\begin{equation}\label{eq:vertexT}
 \Tvertex^{(d)}_{n_1\cdots n_d}
 \equiv \int_\R\dd\nu(x)\prod_{i=1}^{d}f_{n_i}(x)
 =\int_\R\dd x\,\psi_0(x)^{2-d}
   \prod_{i=1}^{d}\psi_{n_i}(x),
\end{equation}
and
\begin{equation}\label{eq:Tedge}
 \Tedge^e_{ab}\equiv q_e^a\delta_{ab},
\end{equation}
respectively. 
The edge tensor identifies $m_{h_{e,s}}=m_{h_{e,t}}=n_e$,
leaving one occupation number per edge.
For two real oscillators, with a half-edge index
$\alpha\equiv (m,n)$, the vertex tensor factorizes as
\begin{equation}\label{eq:complexT}
 V^{(d)}_{\alpha_1\cdots\alpha_d}
 \equiv \Tvertex^{(d)}_{m_1\cdots m_d}
  \Tvertex^{(d)}_{n_1\cdots n_d},
\end{equation}
and an edge carries 
\begin{align}
  E^{e}_{\alpha\alpha'} \equiv q_e^{m+n}\delta_{mm'}\delta_{nn'}.
\end{align}

Equation~\eqref{eq:vertexT} describes the role of a branching vertex:
it integrates a product of oscillator eigenfunctions with a definite
ground-state factor. 
In particular, at degree one and degree two, orthonormality gives
\begin{equation}\label{eq:degree12}
 \Tvertex^{(1)}_n=\delta_{n0},\qquad
 \Tvertex^{(2)}_{nm}=\delta_{nm}.
\end{equation}
A leaf therefore selects the vacuum, and a degree-two vertex preserves
the oscillator state. For degree zero, we set
$\Tvertex^{(0)}\equiv \int\dd\nu=1$. This includes the single-vertex graph.

The formal power-series interpretation of \eqref{eq:realTN} is
particularly simple: each coefficient receives finitely many occupation
assignments, and each vertex integral is a finite Gaussian moment.
It can also be obtained by differentiating the convergent kernel
integral at $\qv=\boldsymbol0$. We use this interpretation before
discussing the convergence of the full contraction.

\subsection{Generating function and strand pairings}
\label{subsec:strandpairings}

\begin{figure}[!htbp]
\centering
\begin{tikzpicture}[every node/.style={font=\small},
                    strand/.style={red!80!black,thick},
                    pairing/.style={blue!70!black,thick},
                    port/.style={circle,draw,fill=white,inner sep=0pt,
                                minimum size=3.5pt},
                    group/.style={draw=black!45,fill=black!5,
                                  rounded corners=2pt}]
 \node at (-.65,3.05) {(a)};
 \foreach \n/\y in {0/2.1,1/1.35,2/.6} {
   \node[left] at (0,\y) {$n_e=\n$};
   \draw[densely dashed,black!65] (.35,\y) -- (3.45,\y);
 }
 \draw[strand] (.35,1.48) -- (3.45,1.48);
 \foreach \y in {.45,.75} {
   \draw[strand] (.35,\y) -- (3.45,\y);
 }
 \foreach \y in {1.48,.45,.75} {
   \node[port] at (.35,\y) {};
   \node[port] at (3.45,\y) {};
 }
 \node[below] at (.35,.33) {$s(e)$};
 \node[below] at (3.45,.33) {$t(e)$};

 \begin{scope}[xshift=8.9cm]
   \node at (-3.15,3.05) {(b)};
   \draw[group] (-.94,1.89) rectangle (.94,2.47);
   \draw[group] (-2.25,.15) rectangle (-1.61,1.43);
   \draw[group] (1.61,.15) rectangle (2.25,1.43);
   \node[above] at (0,2.72) {$n_1=2$};
   \node[below] at (-1.93,.14) {$n_2=3$};
   \node[below] at (1.93,.14) {$n_3=3$};
   \draw[pairing] (-.56,2.06) .. controls (-1.25,2.06) and
     (-1.74,1.69) .. (-1.74,1.15);
   \draw[pairing] (.56,2.06) .. controls (1.25,2.06) and
     (1.74,1.69) .. (1.74,1.15);
   \foreach \y in {.37,.76} {
     \draw[pairing] (-1.74,\y) -- (1.74,\y);
   }
   \node at (-.86,1.49) {$r_{12}=1$};
   \node at (.86,1.49) {$r_{13}=1$};
   \node[below] at (0,.37) {$r_{23}=2$};
   \foreach \x/\labelx/\letter in {-.56/-.37/a,.56/.37/b} {
     \draw[strand] (\x,2.06) -- (\x,2.67);
     \node[port] at (\x,2.06) {};
     \node at (\labelx,2.23) {$\letter$};
   }
   \foreach \y/\letter in {1.15/a,.76/b,.37/c} {
     \draw[strand] (-1.74,\y) -- (-2.54,\y);
     \draw[strand] (1.74,\y) -- (2.54,\y);
     \node[port] at (-1.74,\y) {};
     \node[port] at (1.74,\y) {};
     \node[above,inner sep=1pt] at (-1.91,\y) {$\letter$};
     \node[above,inner sep=1pt] at (1.91,\y) {$\letter$};
   }
 \end{scope}
\end{tikzpicture}
\caption{Strands and vertex pairings. (a) The dashed line is the edge
$e$, the red lines are its $n_e$ strands, and the open circles mark
their endpoints. (b) The short red lines show strand segments at a
degree-three vertex, and the blue lines pair their labelled endpoints.
Each box groups the endpoints on one half-edge.}
\label{fig:strandpairings}
\end{figure}
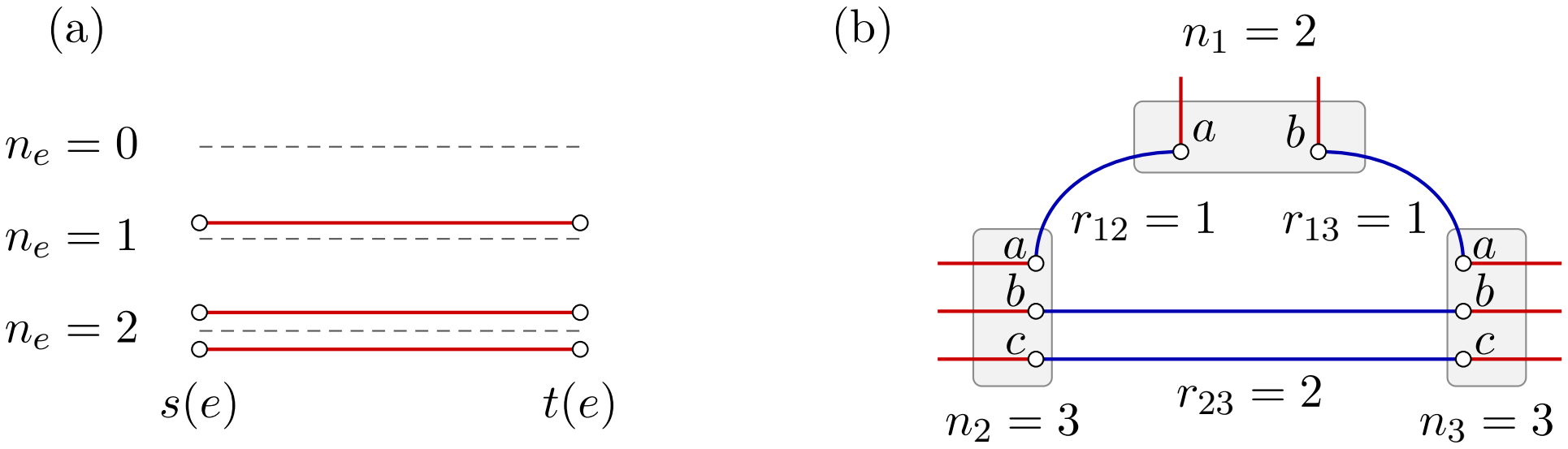

From the definition of the Hermite polynomials \eqref{eq:hermitegen}, 
the generating function of the normalized Hermite polynomials \eqref{eq:fn} becomes
\begin{equation}\label{eq:fngen}
 \sum_{n=0}^{\infty}\frac{u^n}{\sqrt{n!}}f_n(x)
 =e^{-u^2/2+\sqrt2ux}.
\end{equation}
It follows that
\begin{align}\label{eq:Tgen}
 \sum_{n_1,\ldots,n_d\geq0}
 \Tvertex^{(d)}_{n_1\cdots n_d}
 \prod_{i=1}^{d}\frac{u_i^{n_i}}{\sqrt{n_i!}}
 &=\int\dd\nu(x)
   \exp\left[-\frac12\sum_i u_i^2+\sqrt2x\sum_i u_i\right]\nn\\
 &=\exp\left[\frac12\left(\sum_i u_i\right)^2
             -\frac12\sum_i u_i^2\right]
 =\exp\left[\sum_{i<j}u_i u_j\right].
\end{align}
For one real oscillator, the edge tensor \eqref{eq:Tedge} assigns the same occupation
number $n_e$ to the two half-edges of $e$ and gives the weight $q_e^{n_e}$.
We represent this occupation number by $n_e$ auxiliary lines along $e$,
each called a \emph{strand}. Each strand has one endpoint on each
half-edge of $e$, as in Fig.~\ref{fig:strandpairings}(a).
At a degree-$d$ vertex, let $n_i$ be the number of strand endpoints on
its $i$th half-edge. A factor $u_i u_j$ in \eqref{eq:Tgen} pairs an
endpoint on half-edge $i$ with one on half-edge $j$. The cancellation
of the $u_i^2$ terms forbids pairs on the same half-edge. The two
half-edges of a loop are distinct and may pair with each other.

Let $r_{ij}=r_{ji}$ with $r_{ii}=0$ count the pairs between half-edges
$i$ and $j$. Using every endpoint exactly once gives
$\sum_{j\ne i}r_{ij}=n_i$. Comparing coefficients in
\eqref{eq:Tgen}, we write
\begin{equation}\label{eq:Tpairings}
 \Tvertex^{(d)}_{n_1\cdots n_d}
 =\frac{N_{n_1\cdots n_d}}{\sqrt{\prod_i n_i!}},
 \qquad
 N_{n_1\cdots n_d}
 \equiv \left(\prod_i n_i!\right)
 \sum_{\substack{r_{ij}\geq0\ (i<j)\\
                 \sum_{j\ne i}r_{ij}=n_i}}
 \prod_{i<j}\frac{1}{r_{ij}!}.
\end{equation}
To count the pairings, we give the strand endpoints on each half-edge
distinct temporary labels, such as $a,b,c$ in Fig.~\ref{fig:strandpairings}(b).
Two pairings count separately if they connect different pairs of labelled
endpoints, even when their pair counts $r_{ij}$ agree for every $i,j$.
For fixed $r_{ij}$, the endpoints on half-edge $i$ can be assigned to their partner
half-edges in $n_i!/\prod_{j\ne i}r_{ij}!$ ways. 
The two groups assigned to the pair $i,j$ can then be matched in $r_{ij}!$ ways.
The combined count is $\prod_i n_i!/\prod_{i<j}r_{ij}!$.  
Thus $N_{n_1\cdots n_d}$ counts all complete pairings of labelled endpoints between distinct half-edges. It is zero when no pairing exists and one for the empty pairing. 
The denominator in \eqref{eq:Tpairings} comes from the normalization of the Hermite basis. 
In the contraction~\eqref{eq:realTN}, the two factors of $1/\sqrt{n_e!}$ at the ends of $e$ combine to give $1/n_e!$.
For $(n_1,n_2,n_3)=(2,3,3)$, for example, the unique assignment is
$(r_{12},r_{13},r_{23})=(1,1,2)$. There are
$N_{233}=2!\,3!\,3!/(1!\,1!\,2!)=36$ labelled pairings, so the normalized
vertex tensor has entry $\Tvertex^{(3)}_{233}=3\sqrt{2}$.
Figure~\ref{fig:strandpairings}(b) shows one of these pairings.

Grouping the labelled endpoints by half-edge identifies $N_{n_1\cdots n_d}$ with the pure-match count $P_{n_1,\ldots,n_d}$
of Azor, Gillis and Victor~\cite{AzorGillisVictor1982}.
The first equality in \eqref{eq:Tpairings} is therefore their
Theorem~1, Eq.~(10), in the normalization of \eqref{eq:fn}.
Furthermore, the same count appears in the local Gibbs weight of Camia and
Lis~\cite{CamiaLis2017}. In the setting of Sec.~\ref{subsec:loopsoup},
fix the occupation vector $\bs n\equiv (n_e)_{e\in E}$ of the loop soup.
For a vertex $v$ with incident edges $e_1,\ldots,e_d$, let
$\bs n_v\equiv (n_1,\ldots,n_d)$ denote the restriction of $\bs n$
to these edges, where $n_i\equiv n_{e_i}$.
Each traversal of an incident edge contributes one labelled endpoint at $v$.
Following Camia and Lis, we denote by $C_v(\bs n_v)$ the number of
allowed pairings of these endpoints. Thus
\begin{align}
 C_v(\bs n_v)=P_{n_1,\ldots,n_d}=N_{n_1\cdots n_d}.
\end{align}
Using \eqref{eq:Tpairings} in Eq.~(3.1) of Ref.~\cite{CamiaLis2017},
we obtain
\begin{align}
 e^{-H_v^{\rm CL}(\bs n_v)}
 =\frac{C_v(\bs n_v)}{\sqrt{\prod_{i=1}^d n_i!}}
    \prod_{i=1}^d q_{e_i}^{n_i/2}
 =\Tvertex^{(d)}_{n_1\cdots n_d}
    \prod_{i=1}^d q_{e_i}^{n_i/2}.
\end{align}
Each end of $e$ contributes $q_e^{n_e/2}/\sqrt{n_e!}$. Multiplying the local weights
and using Theorem~3.1 of Ref.~\cite{CamiaLis2017}, we obtain
\begin{align}
 \prod_{v\in V}e^{-H_v^{\mathrm{CL}}(\bs n_v)}
 =\left(\prod_{v\in V}C_v(\bs n_v)\right)
    \prod_{e\in E}\frac{q_e^{n_e}}{n_e!}
 =\F_\Gamma(\qv)\,\mathbb P_{\qv}(\bs N_{\mathcal L}=\bs n).
\end{align}
The middle expression is precisely the term of \eqref{eq:realTN}
with occupations $\bs n$ after the half-edge indices have been identified.
Thus the two expansions agree before we sum over occupations.

\subsection{Half-edge Fock-space representation}

For one oscillator, replacing each $u_i$ in \eqref{eq:Tgen} by the
creation operator on half-edge $i$ and acting on the vacuum turns
$u_i^{n_i}/\sqrt{n_i!}$ into the normalized number state $\ket{n_i}$. The exponent
therefore implements the same pairing rule in Fock space. For two real
oscillators, let $\hat{c}_h$ and $\hat{d}_h$ be the annihilation operators on
half-edge $h$. The product of the two generating functions gives
the vertex vector
\begin{equation}\label{eq:vertexstate}
 \ket{V_v}
 \equiv \exp\left[\sum_{\substack{h,h'\in H_v\\h<h'}}
       (\hat{c}_h^\dagger\, \hat{c}_{h'}^\dagger+\hat{d}_h^\dagger\, \hat{d}_{h'}^\dagger)
       \right]\ket0.
\end{equation}
The ordering $h<h'$ only ensures that each unordered pair is counted
once. The edge bra is
\begin{align}\label{eq:edgestate}
 \bra{E_e(q_e)}
 &\equiv \sum_{m,n\geq0}q_e^{m+n}
     {}_{h_{e,s}}\!\bra{m,n}\otimes{}_{h_{e,t}}\!\bra{m,n}\nn\\
 &=\bra0\exp\left[q_e
   (\hat{c}_{h_{e,s}}\,\hat{c}_{h_{e,t}}+\hat{d}_{h_{e,s}}\,\hat{d}_{h_{e,t}})\right].
\end{align}
The complete contraction is
\begin{equation}\label{eq:TNcontraction}
 \zeta_\Gamma(\qv)
 =\bra{\Tedge(\qv)}\mathcal V\rangle,\qquad
 \bra{\Tedge}\equiv \bigotimes_{e\in E}\bra{E_e},\quad
 \ket{\Tvertex}\equiv \bigotimes_{v\in V}\ket{V_v}.
\end{equation}
In particular, $\ket{V_v}=\ket0$ at a leaf and 
\begin{equation}
 \ket{V_v}=\sum_{m,n\geq0}
   \ket{m,n}_{h_1}\otimes\ket{m,n}_{h_2} 
\end{equation}
at degree two,
which is the identity sewing tensor.

Note that the vectors $\ket{V_v}$ are generating vectors rather than normalizable
states in the ordinary tensor-product Hilbert space. 
In fact, their norms diverge already at degree two.  
Equation~\eqref{eq:TNcontraction} therefore denotes a formal contraction, or the analytic function obtained from
its convergent series, and is not asserted to be an inner product of
two normalizable Fock states. This distinction does not affect its
coefficientwise meaning or the convergent Gaussian representation.

To connect the local tensors with the edge adjacency matrix, we identify a
half-edge with an outgoing arc $a\in E_D$. We define
\begin{equation}\label{eq:PS}
 P_{ab}\equiv \delta_{b,\bar a},\qquad
 S_{ab}\equiv \begin{cases}
 1,&s(a)=s(b),\quad a\ne b,\\
 0,&\text{otherwise}.
 \end{cases}
\end{equation}
Then $P$ exchanges the ends of an edge and $S$ pairs distinct half-edges
at a vertex. With the convention of \eqref{eq:W},
\begin{equation}\label{eq:WPS}
 PS=W.
\end{equation}
The weighted symmetric matrix $R\equiv QP=PQ$ has entries
$R_{a\bar a}=q_a$. The two generating tensors take the form
\begin{align}\label{eq:Gaussianstates}
 \ket{\Tvertex}
 &=\exp\left[\frac12\sum_{a,b}S_{ab}
     (\hat{c}_a^\dagger\, \hat{c}_b^\dagger+\hat{d}_a^\dagger\, \hat{d}_b^\dagger)\right]\ket0, \quad
 \bra{\Tedge}
 =\bra0\exp\left[\frac12\sum_{a,b}R_{ab}(\hat{c}_a\,\hat{c}_b+\hat{d}_a\,\hat{d}_b)\right].
\end{align}

The following identity for symmetric matrices \(R\) and \(S\) is useful:
\begin{equation}\label{eq:Gaussianoverlap}
 \bra0e^{\frac12\hat{c}^TR\hat{c}}\,
       e^{\frac12\hat{c}^{\dagger T}S\hat{c}^\dagger}\ket0
 =\det(I-RS)^{-1/2}.
\end{equation}
The branch is fixed by its value one at $R=0$. One way to derive it
is to replace $S$ by $\lambda S$ and denote the overlap by $G(\lambda)$.
The oscillator commutators give
\begin{equation}
 \frac{\bra0e^{\frac12\hat{c}^TR\hat{c}}\,\hat{c}_i^\dagger\, \hat{c}_j^\dagger\,
       e^{\frac\lambda2\hat{c}^{\dagger T}S\hat{c}^\dagger}\ket0}{G(\lambda)}
 =[(I-\lambda RS)^{-1}R]_{ij}.
\end{equation}
Consequently,
\begin{equation}
 \frac{\dd}{\dd\lambda}\log G(\lambda)
 =\frac12\Tr[(I-\lambda RS)^{-1}RS]
 =-\frac12\frac{\dd}{\dd\lambda}\log\det(I-\lambda RS).
\end{equation}
Integration from $\lambda=0$ proves
\eqref{eq:Gaussianoverlap}, in particular as a formal power series.

There are two independent real oscillator species in
\eqref{eq:Gaussianstates}. Their square-root determinants multiply
to give
\begin{equation}\label{eq:TNHashimoto}
 \bra{\Tedge}{\Tvertex}\rangle
 =\det(I-RS)^{-1}
 =\det(I-QW)^{-1}
 =\det(I-WQ)^{-1},
\end{equation}
which reproduces \eqref{eq:hashimoto}. The distinction between $QW$
and $WQ$ is only a convention for placing the scalar weight before or
after a transition; their determinants agree. The local condition
$S_{aa}=0$ excludes a return along the half-edge by which a strand
entered the vertex. It is therefore the tensor origin of the
non-backtracking condition.

\subsection{Oriented strands and the counting of reduced cycles}

We now recover the Euler product \eqref{eq:euler} by joining the strands introduced in
Sec.~\ref{subsec:strandpairings} into cycles. To orient the strands,
we combine the two real oscillators into circular modes as 
\begin{equation}\label{eq:circular}
 \hat{a}_h^\dagger\equiv \frac{\hat{c}_h^\dagger+i \hat{d}_h^\dagger}{\sqrt2},\qquad
 \hat{b}_h^\dagger\equiv \frac{\hat{c}_h^\dagger-i \hat{d}_h^\dagger}{\sqrt2}.
\end{equation}
The annihilation operators are their Hermitian conjugates. Since
\begin{equation}
 \hat{c}_h^\dagger\, \hat{c}_{h'}^\dagger+\hat{d}_h^\dagger\, \hat{d}_{h'}^\dagger
 =\hat{a}_h^\dagger\, \hat{b}_{h'}^\dagger+\hat{b}_h^\dagger\, \hat{a}_{h'}^\dagger,
\end{equation}
the vertex and edge tensors become
\begin{align}\label{eq:orientedtensors}
 \ket{V_v}
 &=\exp\biggl(\sum_{\substack{h,h'\in H_v\\h\ne h'}}
       \hat{a}_h^\dagger\, \hat{b}_{h'}^\dagger\biggr)\ket0,\quad
 \bra{E_e(q_e)}
  =\bra0\exp\left[q_e
   (\hat{a}_{h_{e,s}}\,\hat{b}_{h_{e,t}}+\hat{b}_{h_{e,s}}\,\hat{a}_{h_{e,t}})\right],
\end{align}
respectively.
We interpret the $\hat{a}$ and $\hat{b}$ modes at each half-edge as outgoing and
incoming strand endpoints, respectively. The edge bra joins an outgoing
endpoint at one end of an edge to an incoming endpoint at the other
end. The vertex vector pairs an incoming endpoint with an outgoing
endpoint on a distinct half-edge, which gives the oriented version of the rule in
Fig.~\ref{fig:strandpairings}(b). Following these joins in the closed
network gives directed cycles. The distinct-half-edge rule excludes
backtracking at each join and a tail at the closing join. Each
connected strand component is thus a reduced cycle, possibly a
repetition of a primitive one.

Fixing the number $m_a$ of strands traversing each arc $a$, the expansion
of the edge bras contributes $\prod_a q_a^{m_a}/m_a!$. We assign
temporary labels to the copies on each arc, using the same label at
both ends of each strand. The vertex contractions count bijections
from the labelled incoming endpoints to the labelled outgoing endpoints,
with the inverse-arc pairing excluded. This is the oriented counterpart of the
count $N_{n_1\cdots n_d}$ in \eqref{eq:Tpairings}. For fixed numbers
of pairs between each incoming and outgoing half-edge, the Wick
contractions assign the labelled endpoints to the pairs, and the
factorials in the vertex exponential remove the ordering of pairs of
the same type. The product $\prod_a m_a!$ is the order of the relabeling
group
\begin{equation}
 \mathcal G_{\bs m}\equiv \prod_{a\in E_D}\mathfrak S_{m_a}.
\end{equation}
The contractions in a fixed orbit describe the same unlabelled strand
diagram $\mathcal D$.
By the orbit--stabilizer relation, the number of labelings in that orbit
is $|\mathcal G_{\bs m}|/|\Aut(\mathcal D)|$. Its net contribution is
therefore
\begin{equation}\label{eq:Autweight}
 \frac{\prod_a q_a^{m_a}}{|\Aut(\mathcal D)|}
 =\frac{w({\mathcal D})}{|\Aut(\mathcal D)|}.
\end{equation}
Here the automorphisms preserve
the orientation and the projection of every strand to its arc of the
fixed graph.

Every connected component is uniquely of the form $C^r$, where
$[C]\in\PRC$ and $r\geq1$. Its automorphism group has order $r$:
one may rotate the repeated word by an integral number of primitive
periods. A rotation by an arbitrary number of arcs is not in general an
automorphism preserving the projection to $\Gamma$. If there are
$m_{C,r}$ indistinguishable components of this type, permutations of
the components give the additional factor $m_{C,r}!$. Thus
\begin{equation}\label{eq:Autformula}
 |\Aut(\mathcal D)|
 =\prod_{[C]\in\PRC}\prod_{r\geq1}
    r^{m_{C,r}}m_{C,r}!.
\end{equation}
Therefore, summing over all diagrams gives
\begin{align}\label{eq:strandEuler}
 \zeta_\Gamma(\qv)
 &=\prod_{[C]\in\PRC}\prod_{r\geq1}
   \sum_{m=0}^{\infty}\frac{w(C)^{rm}}{r^m m!}\nn\\
 &=\prod_{[C]\in\PRC}
   \exp\left[\sum_{r=1}^{\infty}\frac{w(C)^r}{r}\right]
 =\prod_{[C]\in\PRC}\frac{1}{1-w(C)}.
\end{align}
The same factors $1/(r^m m!)$ occur in the counting of unoriented loops by Camia and Lis (Lemma~3.5 of Ref.~\cite{CamiaLis2017}).
Here the circular modes in \eqref{eq:circular} keep the two orientations distinct. Each oriented primitive class in \eqref{eq:strandEuler} therefore contributes a separate factor.
The logarithm selects the connected strand components, while the
partition function includes arbitrary disconnected collections. This
is why a connected $r$-fold traversal has weight $1/r$, whereas the
coefficient obtained after summing all collections with the same total
primitive winding is one.

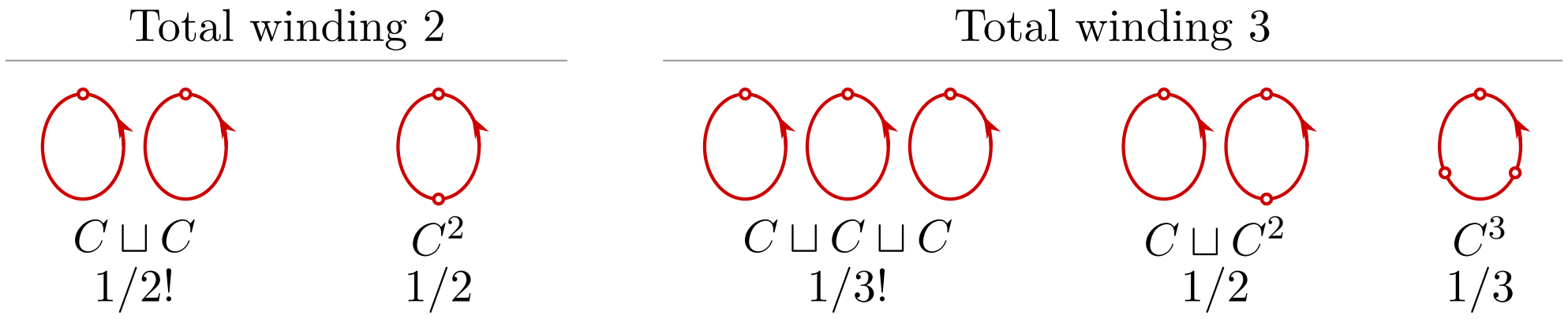
\begin{figure}[!htbp]
\centering
\begin{tikzpicture}[every node/.style={font=\small},
                    strand/.style={red!80!black,thick}]
 \node at (1.28,.98) {Total winding $2$};
 \node at (8.20,.98) {Total winding $3$};
 \draw[black!40] (-1.08,.72) -- (3.63,.72);
 \draw[black!40] (4.43,.72) -- (11.97,.72);

 \foreach \x/\winding in {-.43/1,.43/1,2.55/2,
                          5.12/1,5.98/1,6.84/1,8.63/1,9.49/2,11.28/3} {
   \begin{scope}[xshift=\x cm]
     \draw[strand] (0,0) ellipse[x radius=.34cm,y radius=.44cm];
     \draw[strand,-{Stealth[length=1.8mm,width=1.3mm]}]
       (.34,0) arc[start angle=0,end angle=35,x radius=.34cm,y radius=.44cm];
     \foreach \mark in {1,...,\winding} {
       \pgfmathsetmacro{\angle}{90+360*(\mark-1)/\winding}
       \filldraw[strand,fill=white]
         ({.34*cos(\angle)},{.44*sin(\angle)}) circle[radius=1.15pt];
     }
   \end{scope}
 }

 \foreach \x/\decomposition/\coefficient in
   {0/{C\sqcup C}/{1/2!},2.55/{C^2}/{1/2},
    5.98/{C\sqcup C\sqcup C}/{1/3!},9.06/{C\sqcup C^2}/{1/2},11.28/{C^3}/{1/3}} {
   \node at (\x,-.75) {$\decomposition$};
   \node at (\x,-1.20) {$\coefficient$};
 }
\end{tikzpicture}
\caption{Strand decompositions for a single oriented primitive class $[C]$.
Each loop is one connected component. The marks on a loop count passages
through a fixed position in the cyclic word $C$. The fractions give the
contribution of each diagram to the coefficient of $z^n$, where $z\equiv w(C)$
and $n$ is the total winding.}
\label{fig:strandwindings}
\end{figure}
For example, we fix a single oriented primitive class $[C]$ and let
$z\equiv w(C)$. Figure~\ref{fig:strandwindings} shows the strand decompositions
for total windings two and three. At total winding two, the two possibilities
are two separate one-fold components and one two-fold component 
and their weights add to 
\begin{equation}\label{eq:twowindings}
 \underbrace{\frac{1}{2!}}_{C\sqcup C}
 +\underbrace{\frac12}_{C^2}=1.
\end{equation}
In the same way, at total winding three, the three possibilities give
\begin{equation}\label{eq:threewindings}
 \underbrace{\frac{1}{3!}}_{C\sqcup C\sqcup C}
 +\underbrace{\frac12}_{C\sqcup C^2}
 +\underbrace{\frac13}_{C^3}=1.
\end{equation}
The inverse oriented class supplies a separate factor. On a simple
cycle, combining the two classes gives $(1-Q_C)^{-2}$, in agreement
with the oscillator trace in \eqref{eq:cycletrace}.


\section{Quantum Mechanical Information from Graph Zeta Functions}
\label{sec:observables}

The weighted Ihara zeta function contains more than cycle-counting data:
its square root encodes local oscillator overlaps and thermal correlation
functions. We make this statement explicit by selecting coefficients of
independent edge weights. All square roots below are the branches equal
to one at the origin. Coefficient identities are understood as Taylor
identities near the origin; real kernel integrals are used in the positive
Gaussian domain specified in Sec.~\ref{sec:kernel}.

\subsection{Edge-weight coefficients and Hermite integrals}
\label{subsec:Hermitecoefficients}

The real vertex tensor defined in \eqref{eq:vertexT} has the
Hermite-polynomial representation
\begin{equation}\label{eq:Hermiteoverlap}
 \Tvertex^{(d)}_{n_1\cdots n_d}
 = \int_\R\dd\nu(x)\prod_{i=1}^{d}f_{n_i}(x)
 =\frac{1}{\sqrt\pi\prod_{i=1}^d\sqrt{2^{n_i}n_i!}}
   \int_\R\dd x\,e^{-x^2}\prod_{i=1}^d H_{n_i}(x).
\end{equation}
Let us write $\coeff{M}{F}$ for the coefficient of a monomial $M$ in a power series $F$.
Since expanding each edge kernel as in \eqref{eq:normspectral} gives
\begin{equation}\label{eq:coefficientdictionary}
 \coeff{\prod_eq_e^{n_e}}{\zeta_\Gamma(\qv)^{1/2}}
 =\prod_{v\in V}\Tvertex^{(d_v)}_{\{n_{e(h)}:h\in H_v\}}, 
\end{equation}
\eqref{eq:Hermiteoverlap} shows that each coefficient of $\zeta_\Gamma(\qv)^{1/2}$ is a product of Gaussian integrals of Hermite polynomials. 
A loop contributes its label twice at the same vertex. 
With independent edge weights, choosing which coefficient to extract fixes the occupation number $n_e$ on each edge. 
By choosing different coefficients, we can therefore select different Hermite integrals as factors in \eqref{eq:coefficientdictionary}.
The measure in \eqref{eq:Hermiteoverlap} is essential: these are ground-state-normalized overlaps, rather than unweighted products of oscillator wave functions.

Simple examples illustrate how to recover overlaps from coefficients.
For the two-edge cycle $C_2$ with independent weights $q_1,q_2$,
\eqref{eq:cycletrace} gives $\F_{C_2}=(1-q_1q_2)^{-1}$.
Both vertices contribute the same overlap in
\eqref{eq:coefficientdictionary}, so
\[
 \coeff{q_1^m q_2^n}{\F_{C_2}}
 =\bigl(\Tvertex^{(2)}_{mn}\bigr)^2
 =\delta_{mn}.
\]
This recovers $\Tvertex^{(2)}_{mn}=\delta_{mn}$, since each diagonal overlap
is the integral of $f_n(x)^2$ against the positive measure $\dd\nu(x)$.

\begin{figure}[!htbp]
\centering
\begin{tikzpicture}[every node/.style={font=\small}]
 \node at (-2.65,1.65) {(a)};
 \draw (-1.05,0) circle (1.05cm);
 \draw (1.05,0) circle (1.05cm);
 \fill (0,0) circle (1.5pt);
 \node[left] at (-2.10,0) {$a$};
 \node[right] at (2.10,0) {$b$};

 \begin{scope}[xshift=8.5cm]
   \node at (-2.65,1.65) {(b)};
   \coordinate (leftend) at (-2.10,0);
   \coordinate (rightend) at (2.10,0);
   \draw (leftend) .. controls (-1.05,1.40) and (1.05,1.40) .. (rightend);
   \draw (leftend) -- (rightend);
   \draw (leftend) .. controls (-1.05,-1.40) and (1.05,-1.40) .. (rightend);
   \foreach \vertex in {leftend,rightend}
     \fill (\vertex) circle (1.5pt);
   \node[above] at (0,1.05) {$a$};
   \node[above] at (0,0) {$b$};
   \node[above] at (0,-1.05) {$c$};
 \end{scope}
\end{tikzpicture}
\caption{(a) Two loops of weights $a$ and $b$ sharing one vertex.
(b) A $\theta$ graph with three parallel edges of weights $a$, $b$,
and $c$.}
\label{fig:overlapgraphs}
\end{figure}
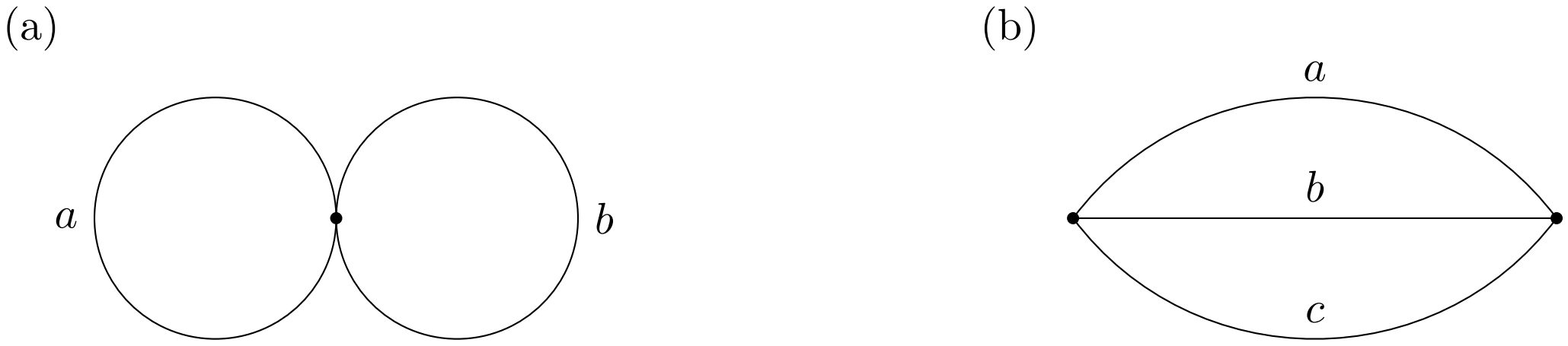

For the two loops sharing a vertex in Fig.~\ref{fig:overlapgraphs}(a) with weights $a,b$, sewing gives
\begin{align}\label{eq:bowtiedictionary}
 \F_B(a,b)
 &=\int\dd\nu(x)\,\knorm_a(x,x)\,\knorm_b(x,x)
 =\sum_{m,n\geq0}a^m b^n\, \Tvertex^{(4)}_{mmnn}\nn\\
 &=\frac{1}{\sqrt{(1-a)(1-b)(1-a-b-3ab)}}.
\end{align}
For example, $[ab]\F_B=3$ and $[ab^2]\F_B=5$ yield
$\Tvertex^{(4)}_{1111}=3$ and $\Tvertex^{(4)}_{1122}=5$.
More generally, Eqs.~(23) and (24) of Ref.~\cite{AzorGillisVictor1982}
give, in our normalization,
\[
 \coeff{a^m b^n}{\F_B(a,b)}
 =\Tvertex^{(4)}_{mmnn}
 =\sum_{j=0}^{\min(m,n)}
   \binom{2j}{j}\binom{m}{j}\binom{n}{j}.
\]
Thus \eqref{eq:bowtiedictionary} gives a bivariate generating function
for these normalized Hermite integrals.

For the $\theta$ graph in
Fig.~\ref{fig:overlapgraphs}(b) with edge weights $a,b,c$, we obtain
\begin{align}\label{eq:thetadictionary}
 \F_\theta(a,b,c)
 =\sum_{n,m,k\geq0}a^n b^m c^k\,\bigl(\Tvertex^{(3)}_{nmk}\bigr)^2
 =\frac{1}{\sqrt{(1-ab-ac-bc)^2-4a^2b^2c^2}}.
\end{align}
For example, $[ab]\F_\theta=1$ and $[a^2bc]\F_\theta=2$. 
The overlaps are nonnegative by \eqref{eq:Tpairings}, so these coefficients give $\Tvertex^{(3)}_{110}=1$ and $\Tvertex^{(3)}_{211}=\sqrt{2}$.

\subsection{Recovering arbitrary Hermite integrals with fan graphs}
\label{subsec:fan}

The examples in Sec.~\ref{subsec:Hermitecoefficients} involve repeated
indices or squares of overlaps. We now show how to recover a Hermite
overlap with arbitrary indices from a single coefficient of the square
root of a weighted Ihara zeta function.

The construction follows from \eqref{eq:coefficientdictionary}. To
isolate an $n$-point overlap, we choose a graph with one central vertex
of degree $n$ and all other vertices of degree two or three. The center
contributes the desired overlap. The remaining factors are two- and
three-point overlaps, which we can evaluate explicitly and divide out
if we choose the edge occupations so that none of these factors vanish.

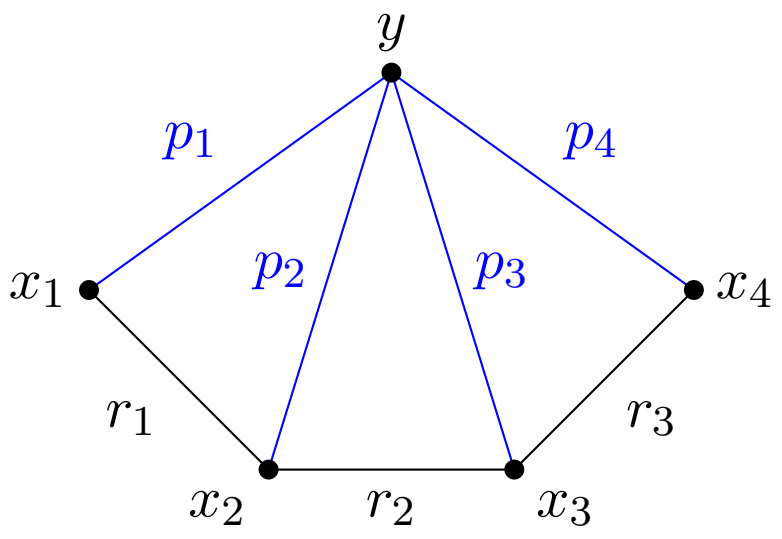
\begin{figure}[htbp]
\centering
\begin{tikzpicture}[scale=1.25,every node/.style={font=\small}]
 \coordinate (y) at (0,1.5);
 \coordinate (x1) at (-1.6,.35);
 \coordinate (x2) at (-.65,-.6);
 \coordinate (x3) at (.65,-.6);
 \coordinate (x4) at (1.6,.35);
 \draw[blue] (y)--node[above left] {$p_1$} (x1);
 \draw[blue] (y)--node[left] {$p_2$} (x2);
 \draw[blue] (y)--node[right] {$p_3$} (x3);
 \draw[blue] (y)--node[above right] {$p_4$} (x4);
 \draw (x1)--node[below left] {$r_1$} (x2)
             --node[below] {$r_2$} (x3)
             --node[below right] {$r_3$} (x4);
 \foreach \p in {y,x1,x2,x3,x4} \fill (\p) circle (1.5pt);
 \node[above] at (y) {$y$};
 \node[left] at (x1) {$x_1$};\node[below left] at (x2) {$x_2$};
 \node[below right] at (x3) {$x_3$};\node[right] at (x4) {$x_4$};
\end{tikzpicture}
\caption{The fan graph $\mathrm{Fan}_4$. The occupations of the spokes
(blue) fix the indices of the central overlap. We choose the occupations
along the outer path (black) so that the outer vertices give a nonzero
factor.}
\label{fig:fanprobe}
\end{figure}

The fan graph $\mathrm{Fan}_n$ ($n\geq3$) has precisely this structure.
Its center $y$ is joined to the outer vertices $x_1,\ldots,x_n$ by
spokes of weights $p_1,\ldots,p_n$. The edges $(x_j,x_{j+1})$ of
weights $r_j$ form an outer path. Its endpoints have degree two and
its internal vertices have degree three. Figure~\ref{fig:fanprobe}
shows $\mathrm{Fan}_4$.

The square root of the weighted Ihara zeta function of the fan is
\begin{equation}\label{eq:fanintegral}
 \F_{\mathrm{Fan}_n}(\bs p,\bs r)
 =\int\dd\nu(y)\prod_{i=1}^n\dd\nu(x_i)
   \prod_{i=1}^n\knorm_{p_i}(y,x_i)
   \prod_{j=1}^{n-1}\knorm_{r_j}(x_j,x_{j+1}).
\end{equation}
To recover $\Tvertex^{(n)}_{m_1\cdots m_n}$, we fix the occupation of
each spoke $(y,x_i)$ at $m_i$. We are free to choose the occupations
$k_j$ of the outer edges $(x_j,x_{j+1})$. For any such choice,
\eqref{eq:coefficientdictionary} gives
\begin{equation}\label{eq:fancoefficient}
 \coeff{\prod_{i=1}^n p_i^{m_i}\prod_{j=1}^{n-1}r_j^{k_j}}
 {\F_{\mathrm{Fan}_n}}
 =\Tvertex^{(n)}_{m_1\cdots m_n}\,B_{\bs m}(\bs k),
\end{equation}
where the two endpoints and the internal vertices of the outer path
contribute
\begin{equation}\label{eq:fanouter}
 B_{\bs m}(\bs k)
 \equiv \delta_{k_1\,m_1}\,\delta_{k_{n-1}\,m_n}
   \prod_{i=2}^{n-1}\Tvertex^{(3)}_{k_{i-1}\,m_i\,k_i}.
\end{equation}
All the factors in \eqref{eq:fanouter} are explicitly known.
It therefore suffices to find one $\bs k$ for which
$B_{\bs m}(\bs k)\ne 0$.

\subsubsection*{Choice of the outer occupation numbers}

By the pairing rule in \eqref{eq:Tpairings}, the central overlap
vanishes if $\sum_i m_i$ is odd or if any $m_i$ exceeds half the total.
We may therefore assume that
\[
 \sum_{i=1}^n m_i=2M,\qquad m_i\leq M\quad(1\leq i\leq n),
 \qquad M\in\N_0.
\]

To choose $\bs k$, we return to the strand picture of
Sec.~\ref{subsec:strandpairings}. Remove the central vertex $y$,
leaving $2M$ free strand endpoints on the spokes. A strand that
enters the outer path along a spoke cannot reverse direction, so it
must leave along a different spoke. Thus the pairings at the outer
vertices induce a pairing of the free endpoints.

Consider a cut across the outer edge $(x_j,x_{j+1})$. There are
$S_j\equiv\sum_{i=1}^j m_i$ free endpoints to the left of the cut
and $2M-S_j$ to the right. Since no strand can cross the cut twice,
$k_j$ counts the pairs with one endpoint on each side. Hence
$k_j\leq S_j$ and $k_j\leq 2M-S_j$.

\begin{figure}[htbp]
\centering
\begin{tikzpicture}[xscale=.97,every node/.style={font=\small},
  group/.style={draw=black!40,fill=black!4,rounded corners=2pt},
  strand/.style={line width=1.15pt,line cap=round,
                 preaction={draw=white,line width=3pt}}]
 \definecolor{pairA}{HTML}{1462A2}
 \definecolor{pairB}{HTML}{C64B09}
 \definecolor{pairC}{HTML}{00765D}
 \definecolor{pairD}{HTML}{823B9C}
 \node at (0,2.55) {(a)};
 \foreach \xl/\xr/\i in {-.29/.29/1,.79/2.03/2,2.53/4.43/3,4.93/6.17/4}{
   \draw[group] (\xl,.02) rectangle (\xr,.74);
   \node at ({(\xl+\xr)/2},-.33) {$x_{\i}$};
 }
 \foreach \i/\x in {1/0,2/1.08,3/1.74,4/2.82,5/3.48,6/4.14,7/5.22,8/5.88}{
   \coordinate (end\i) at (\x,.74);
   \node at (\x,.37) {$\i$};
 }
 \foreach \i/\j/\col in {1/5/pairA,2/6/pairB,3/7/pairC,4/8/pairD}{
   \draw[strand,\col] (end\i) .. controls +(0,2.21) and +(0,2.21) .. (end\j);
   \fill[\col] (end\i) circle (1.9pt) (end\j) circle (1.9pt);
 }
 \begin{scope}[shift={(7.57,0)}]
   \node at (-.78,2.55) {(b)};
   \foreach \xl/\xr/\i in {-.32/.32/1,1.47/2.53/2,3.67/5.23/3,6.37/7.43/4}{
     \draw[group] (\xl,0) rectangle (\xr,1.66);
     \node at ({(\xl+\xr)/2},-.33) {$x_{\i}$};
   }
   \foreach \x/\i/\k in {.89/1/1,3.10/2/3,5.80/3/2}{
     \draw[black!55,densely dashed] (\x,1.73) -- (\x,-.37);
     \node at (\x,-.63) {$k_{\i}=\k$};
   }
   \foreach \i/\j/\xl/\xr/\y/\col in {
       1/5/0/4.45/.23/pairA,2/6/1.78/4.93/.63/pairB,
       3/7/2.22/6.68/1.03/pairC,4/8/3.97/7.12/1.43/pairD}{
     \draw[strand,\col,rounded corners=3pt]
       (\xl,2.10) -- (\xl,\y) -- (\xr,\y) -- (\xr,2.10);
     \fill[\col] (\xl,2.10) circle (1.9pt) (\xr,2.10) circle (1.9pt);
     \node at (\xl,2.42) {$\i$};
     \node at (\xr,2.42) {$\j$};
   }
 \end{scope}
\end{tikzpicture}
\caption{Outer occupations for $\mathrm{Fan}_4$ with $\bs m=(1,2,3,2)$.
(a) The boxes group the endpoints by spoke. Each arc pairs $a$ with
$a+4$. (b) The same colors trace the pairs along the outer path.
The numbers of strands crossing the dashed cuts are $1$, $3$ and $2$.}
\label{fig:fanpairing}
\end{figure}
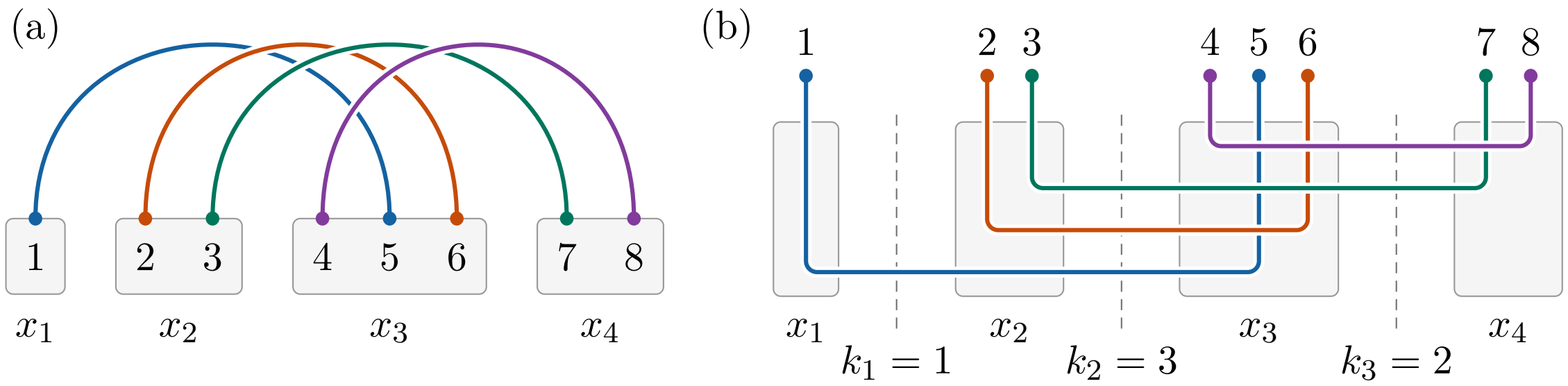

We now construct a pairing that attains the upper bound
at every cut simultaneously.
Label the free endpoints from $1$ to $2M$ in the order
of the spokes $x_1,\ldots,x_n$, assigning consecutive
labels to the endpoints on each spoke.
We then pair the endpoint labelled $a$ with the endpoint
labelled $a+M$ for each $a=1,\ldots,M$ (see Fig.~\ref{fig:fanpairing}).
Each spoke carries at most $M$ consecutive labels, so two labels
that differ by $M$ must lie on distinct spokes. Join each pair along
the unique simple path between the corresponding outer vertices.
At each outer vertex this pairs strands on distinct half-edges,
as required by \eqref{eq:Tpairings}.

If $S_j\leq M$, every endpoint on the left belongs to the first half
of the list and has its partner on the right. Exactly $S_j$ strands
therefore cross the cut. If $S_j\geq M$, every endpoint on the right
has its partner on the left, giving $2M-S_j$ crossings.
Thus a single pairing attains the upper bound at every cut.
We therefore choose the outer occupation numbers to be
\begin{equation}\label{eq:fanlabels}
 k_j\equiv \min(S_j,2M-S_j),\qquad 1\leq j\leq n-1.
\end{equation}
Since this construction provides an allowed pairing at
each outer vertex, every factor in \eqref{eq:fanouter}
is positive, and hence $B_{\bs m}(\bs k)>0$.

Consider $\mathrm{Fan}_4$ with $\bs m=(1,2,3,2)$. Since $M=4$, the
pairs are $(1,5)$, $(2,6)$, $(3,7)$ and $(4,8)$, as shown in
Fig.~\ref{fig:fanpairing}(a). The three cuts in
Fig.~\ref{fig:fanpairing}(b) divide the endpoints into groups of
sizes $(1,7)$, $(3,5)$ and $(6,2)$, respectively. Counting the
strands crossing each cut gives $\bs k=(1,3,2)$.

We now evaluate $B_{\bs m}(\bs k)$ for the choice \eqref{eq:fanlabels}.
For three indices, \eqref{eq:Tpairings} gives
\begin{equation}\label{eq:threeoverlap}
 \Tvertex^{(3)}_{abc}=
 \begin{cases}
 \displaystyle\frac{\sqrt{a!\,b!\,c!}}{\alpha!\,\beta!\,\gamma!},
   &\alpha,\beta,\gamma\in\N_0,\\[4pt]
 0,&\text{otherwise},
 \end{cases}
 \quad
 \alpha\equiv \frac{a+b-c}{2},\quad
 \beta\equiv \frac{a+c-b}{2},\quad
 \gamma\equiv \frac{b+c-a}{2},
\end{equation}
in agreement with Eqs.~(20) and (21) of Ref.~\cite{AzorGillisVictor1982}
after normalization. Since $\Tvertex^{(3)}_{0ab}=\delta_{ab}$, setting
$k_0\equiv k_n\equiv 0$ lets us include both endpoints in the product
\[
 B_{\bs m}(\bs k)=\prod_{i=1}^n
 \Tvertex^{(3)}_{k_{i-1}\,m_i\,k_i}.
\]

Choose $\ell$ such that $S_{\ell-1}\leq M\leq S_\ell$, with
$S_0\equiv 0$. Before $x_\ell$ the occupations increase according to
$k_i=k_{i-1}+m_i$, and after $x_\ell$ they decrease according to
$k_{i-1}=k_i+m_i$. In both cases one index is the sum of the other
two. Substituting into \eqref{eq:threeoverlap} and cancelling adjacent
factorials gives
\begin{align}
 \prod_{i<\ell} \Tvertex^{(3)}_{k_{i-1}\,m_i\, k_i}
 =\sqrt{\frac{k_{\ell-1}!}{\prod_{i<\ell}m_i!}},
 \qquad
 \prod_{i>\ell} \Tvertex^{(3)}_{k_{i-1}\,m_i\, k_i}
 =\sqrt{\frac{k_\ell!}{\prod_{i>\ell}m_i!}}.
\end{align}
At $x_\ell$, let $u\equiv M-S_{\ell-1}$ and $v\equiv S_\ell-M$.
Then $(k_{\ell-1},m_\ell,k_\ell)=(M-u,u+v,M-v)$, so that
\begin{align}
 \Tvertex^{(3)}_{M-u,\,u+v,\,M-v}
 =\frac{\sqrt{(M-u)!\,(u+v)!\,(M-v)!}}
        {v!\,(M-u-v)!\,u!}.
\end{align}
Multiplying these three contributions for the choice \eqref{eq:fanlabels},
we obtain
\begin{equation}\label{eq:Bm}
 B_{\bs m}\equiv B_{\bs m}(\bs k)
 =\frac{(M-u)!\,(M-v)!}
        {(M-u-v)!\,\sqrt{\prod_{i=1}^n m_i!}}
   \binom{u+v}{u}.
\end{equation}
Since $u,v\geq0$ and $M-u-v=M-m_\ell\geq0$, this expression is
manifestly positive, in agreement with the strand construction. If $S_j=M$
for some $j$, we can take $\ell=j$, so $v=0$ and
$B_{\bs m}=M!/\sqrt{\prod_i m_i!}$.

\subsubsection*{Determinant formula and recovery of Hermite integrals}

Having evaluated the contribution of the outer vertices, we now compute
the coefficient on the left-hand side of \eqref{eq:fancoefficient}.
For this purpose, we express the reciprocal zeta function of the fan
as an $n\times n$ determinant.

Every reduced cycle visits the center $y$, since the outer path is a
tree. Between consecutive visits, the cycle leaves $y$ along spoke $i$,
follows the unique simple path from $x_i$ to $x_j$ and returns along spoke
$j\ne i$. We collect the weights of these excursions in a matrix
$H\equiv H^{(\bs p,\bs r)}$ with $H_{ii}\equiv 0$ and
\begin{equation}
 H_{ij}\equiv p_i p_j\prod_{a=\min(i,j)}^{\max(i,j)-1}r_a
 \qquad (i\ne j).
\end{equation}
After returning along spoke $j$, the cycle may next leave along any
spoke $k\ne j$. Summing over the return spoke $j$ gives the transition
matrix for successive departures,
\begin{equation}
 [H(\bs 1_n-I_n)]_{ik}=\sum_{j\ne k}H_{ij},
\end{equation}
where every entry of $\bs 1_n$ is one. Conversely, a cyclic sequence
of excursions satisfying this restriction at every join determines a
reduced cycle up to cyclic shifts. This correspondence preserves weights
and repetition numbers. Applying the trace expansion \eqref{eq:logzeta}
to the transition matrix gives
\begin{equation}\label{eq:fandeterminant}
 D_n(\bs p,\bs r)\equiv\zeta_{\mathrm{Fan}_n}(\bs p,\bs r)^{-1}
 =\det\!\bigl(I_n-H(\bs 1_n-I_n)\bigr).
\end{equation}

Combining \eqref{eq:fancoefficient}, \eqref{eq:Bm} and
\eqref{eq:fandeterminant}, we obtain the recovery formula
\begin{equation}\label{eq:fanrecovery}
 \boxed{
 \Tvertex^{(n)}_{m_1\cdots m_n}
 =\frac{1}{B_{\bs m}}\,
  \coeff{\prod_{i=1}^n p_i^{m_i}\prod_{j=1}^{n-1} r_j^{k_j}}
  {D_n(\bs p,\bs r)^{-1/2}}
 }
\end{equation}
with the outer occupations $k_j$ given by \eqref{eq:fanlabels}.
Multiplying by $\sqrt\pi\prod_i\sqrt{2^{m_i}m_i!}$ gives the Gaussian
integral of the unnormalized Hermite polynomials in
\eqref{eq:Hermiteoverlap}.

Only a finite polynomial is needed to compute this coefficient.
Every monomial in $1-D_n$ has total degree at least two in the spoke
weights $\bs p$, whereas the requested degree is $\sum_i m_i=2M$.
Thus in \eqref{eq:fanrecovery} we may replace $D_n^{-1/2}$ by
\[
 \sum_{s=0}^{M}\frac{1}{4^s}\binom{2s}{s}(1-D_n)^s.
\]
For $M=0$, both this polynomial and $B_{\bs m}$ equal one.
Together with \eqref{eq:degree12} and $\Tvertex^{(0)}=1$, the fan
construction recovers every local Hermite integral.

We now compare \eqref{eq:fanrecovery} with the linearization formula
of Azor, Gillis and Victor~\cite{AzorGillisVictor1982}. For two factors,
their Eq.~(15) gives, in our normalization,
$f_a f_b=\sum_{c=0}^{a+b}\Tvertex^{(3)}_{abc}f_c$.
Applying this identity successively to $f_{m_1}\cdots f_{m_n}$ and
taking the coefficient of $f_0$ gives
\[
 \Tvertex^{(n)}_{m_1\cdots m_n}
 =\sum_{k_1,\ldots,k_{n-1}\geq 0} B_{\bs m}(\bs k).
\]
For fixed $\bs m$, only finitely many terms contribute to this sum.
The independent edge weights on the outer path of the fan allow us to
fix $\bs k$. We can therefore recover the same overlap by dividing a
single coefficient of $D_n^{-1/2}$ by the corresponding nonzero factor
$B_{\bs m}(\bs k)$.

For example, consider $\mathrm{Fan}_4$ with $\bs m=(1,1,1,1)$.
Equation~\eqref{eq:fanlabels} gives $\bs k=(1,2,1)$.
Expanding $D_4^{-1/2}$ through $s=2$ gives
\begin{equation}\label{eq:fanexample}
 \coeff{p_1p_2p_3p_4r_1r_2^2r_3}{D_4^{-1/2}}=6.
\end{equation}
Since $B_{\bs m}(1,2,1)=2$ by \eqref{eq:Bm}, \eqref{eq:fanrecovery}
gives $\Tvertex^{(4)}_{1111}=6/2=3$.
The linearization formula gives the same result by summing the two
nonzero terms $B_{\bs m}(1,0,1)+B_{\bs m}(1,2,1)=1+2=3$.

We now return to the example in Fig.~\ref{fig:fanpairing}, with
$\bs m=(1,2,3,2)$ and $\bs k=(1,3,2)$. Expanding $D_4^{-1/2}$
through $s=4$ gives
\begin{equation}
 \coeff{p_1p_2^2p_3^3p_4^2r_1r_2^3r_3^2}{D_4^{-1/2}}=72.
\end{equation}
Since $B_{(1,2,3,2)}=3\sqrt6$ by \eqref{eq:Bm}, the recovery formula
\eqref{eq:fanrecovery} gives
\[
 \Tvertex^{(4)}_{1232}=\frac{72}{3\sqrt6}=4\sqrt6.
\]
In both examples, a single coefficient of the square root of the
weighted Ihara zeta function determines the Hermite overlap with
the prescribed indices.

\subsection{Position correlation functions from additional edges}
\label{subsec:cyclecorrelators}

We have used the weighted Ihara zeta function to evaluate Gaussian
integrals of products of Hermite polynomials. We now show how to extract
thermal correlation functions of the harmonic oscillator. As we saw in
Sec.~\ref{subsec:treespaths}, the square root of the Ihara zeta function
of a cycle is the partition function of a single oscillator with its
ground-state energy shifted to zero. Adding an edge to the cycle inserts
a normalized Mehler kernel into the graph integral. Expanding this kernel in the
new edge weight generates operator insertions at the two endpoints.

Label the vertices of $C_L$ by $1,\ldots,L$ in cyclic order and assign
the weight $q_j\equiv e^{-s_j}$ to the edge from $j$ to $j+1$, with
$s_j>0$ and vertex indices taken modulo $L$. The Euclidean propagation
time along this edge is $s_j$. Starting at $t_1\equiv 0$, we associate
the time $t_j\equiv\sum_{\ell<j}s_\ell$ with vertex $j$. The total time
around the cycle is the inverse temperature $\beta\equiv\sum_{j=1}^L s_j$.
Thus
\begin{equation}\label{eq:thermalnotation}
 Z_\beta\equiv \F_{C_L}(\qv)=\Tr e^{-\beta\hat n}=\frac{1}{1-Q},
 \qquad Q\equiv\prod_{j=1}^L q_j=e^{-\beta}.
\end{equation}
We write the position operator at vertex $j$ as
\begin{equation}\label{eq:positiontime}
 \hat x_j\equiv \hat x(t_j)\equiv e^{t_j\hat n}\, \hat x\,  e^{-t_j\hat n}.
\end{equation}
For polynomials $P_j$, the thermal correlation function is
\begin{equation}\label{eq:thermalexpectation}
 \left\langle\mathrm T\prod_{j=1}^L P_j(\hat x_j)\right\rangle_\beta
 \equiv \frac{1}{Z_\beta}\Tr\left(e^{-\beta\hat n}\,
       \mathrm T\prod_{j=1}^L P_j(\hat x_j)\right),
\end{equation}
where $\mathrm T$ places operators at later Euclidean times to the left.
With \eqref{eq:positiontime}, the trace in \eqref{eq:thermalexpectation}
is defined by the ordered product
\begin{equation}\label{eq:orderedtrace}
 \Tr\left[e^{-s_L\hat n}\,P_L(\hat x)\cdots
          e^{-s_2\hat n}\,P_2(\hat x)\,e^{-s_1\hat n}\,P_1(\hat x)\right].
\end{equation}
Each edge contributes a propagator and each vertex a polynomial,
with $P_j=1$ at vertices without insertions. Inserting a complete set
of position eigenstates at each vertex and using the normalized Mehler
kernel, we obtain
\begin{equation}\label{eq:cycleinsertions}
 \left\langle\mathrm T\prod_{j=1}^L P_j(\hat x_j)\right\rangle_\beta
 =\frac{1}{\F_{C_L}(\qv)}
  \int\prod_{j=1}^L\dd\nu(x_j)
  \prod_{j=1}^L\knorm_{q_j}(x_j,x_{j+1})
  \prod_{j=1}^L P_j(x_j),
\end{equation}
where $x_{L+1}\equiv x_1$. Thus an insertion of $P_j(\hat x_j)$
multiplies the cycle integrand by $P_j(x_j)$.

Adding an edge $(i,j)$ of weight $h$ multiplies the same integrand by
$\knorm_h(x_i,x_j)$. Applying \eqref{eq:cycleinsertions} term by term
to the spectral expansion \eqref{eq:normspectral} gives
\[
 \frac{\F_{C_L+(i,j)}(\qv,h)}{\F_{C_L}(\qv)}
 =\left\langle\mathrm T\,\knorm_h(\hat x_i,\hat x_j)\right\rangle_\beta.
\]
Here $\mathrm T$ acts on the two operator factors in each term
$h^r f_r(\hat x_i)f_r(\hat x_j)$ of the expansion.

\subsubsection*{Position correlators from first-order coefficients}

Since $f_1(x)=\sqrt2x$, the normalized Mehler kernel has the expansion
\[
 \knorm_h(x_i,x_j)=1+2hx_ix_j+O(h^2).
\]
The coefficient of $h$ therefore gives twice the thermal two-point function,
\begin{equation}\label{eq:edge2point}
 \coeff{h}{\frac{\F_{C_L+(i,j)}}{\F_{C_L}}}
 =2\langle\mathrm T\,\hat x_i\,\hat x_j\rangle_\beta\equiv 2G_{ij}.
\end{equation}

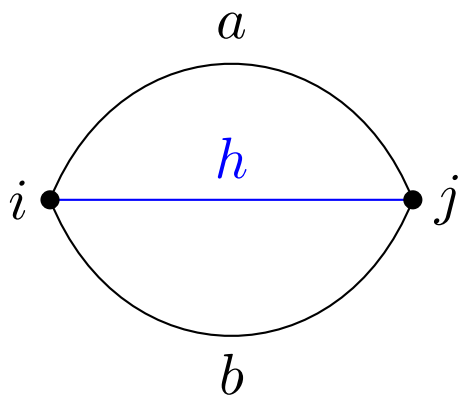
\begin{figure}[htbp]
\centering
\begin{subfigure}[b]{.43\textwidth}
\centering
\begin{tikzpicture}[scale=1.2,every node/.style={font=\small}]
 \draw (0,0) .. controls (.4,1) and (1.6,1) .. (2,0);
 \draw (0,0) .. controls (.4,-1) and (1.6,-1) .. (2,0);
 \draw[blue] (0,0)--node[above] {$h$} (2,0);
 \fill (0,0) circle (1.5pt);\fill (2,0) circle (1.5pt);
 \node[left] at (0,0) {$i$};\node[right] at (2,0) {$j$};
 \node at (1,.96) {$a$};\node at (1,-.96) {$b$};
\end{tikzpicture}
\caption{The coefficient of $h$ gives $2G_{ij}$.}
\end{subfigure}\hfill
\begin{subfigure}[b]{.51\textwidth}
\centering
\begin{tikzpicture}[scale=1.2,every node/.style={font=\small}]
 \coordinate (u1) at (0,1.05);\coordinate (u2) at (-1.05,0);
 \coordinate (u3) at (0,-1.05);\coordinate (u4) at (1.05,0);
 \draw (u1)--node[above left] {$q_1$} (u2)
            --node[below left] {$q_2$} (u3)
            --node[below right] {$q_3$} (u4)
            --node[above right] {$q_4$} (u1);
 \draw[blue] (u1) to[bend left=30] node[right] {$h_1$} (u2);
 \draw[blue] (u3) to[bend left=30] node[left] {$h_2$} (u4);
 \foreach \p in {u1,u2,u3,u4} \fill (\p) circle (1.5pt);
 \node[above] at (u1) {$1$};\node[left] at (u2) {$2$};
 \node[below] at (u3) {$3$};\node[right] at (u4) {$4$};
\end{tikzpicture}
\caption{The coefficient of $h_1h_2$ gives four times the four-point function.}
\end{subfigure}
\caption{Extra edges (blue) generate insertions on a cycle (black).
Each black edge may represent a path after degree-two vertices have
been integrated out. We take the coefficients after dividing by the
original cycle trace.}
\label{fig:cycleprobes}
\end{figure}

To evaluate \eqref{eq:edge2point} for distinct vertices $i$ and $j$,
let $\tau\equiv |t_i-t_j|$. The products of the edge weights along the
two paths from $i$ to $j$ are $a\equiv e^{-\tau}$ and
$b\equiv e^{-(\beta-\tau)}$, with $ab=Q$. Integrating out the degree-two
vertices as in Sec.~\ref{subsec:treespaths} reduces the enlarged graph
to the $\theta$ graph in Fig.~\ref{fig:cycleprobes}(a).
From \eqref{eq:thetadictionary} we find
\begin{equation}\label{eq:thetafirstorder}
 \F_\theta(a,b,h)=\frac{1}{1-ab}
       +\frac{a+b}{(1-ab)^2}h+O(h^2).
\end{equation}
Dividing the coefficient of $h$ by $2Z_\beta$ gives
$(a+b)/[2(1-Q)]$ for the two-point function.
We can check this result directly in the oscillator basis.
Using $\hat x\ket n=(\sqrt{n+1}\ket{n+1}+\sqrt n\ket{n-1})/\sqrt2$,
we obtain
\begin{equation}\label{eq:twopointtrace}
 \Tr\left(e^{-(\beta-\tau)\hat n}\,\hat x\,
          e^{-\tau\hat n}\,\hat x\right)
 =\frac12\sum_{n\geq0}Q^n\bigl((n+1)a+na^{-1}\bigr)
 =\frac{a+b}{2(1-Q)^2}.
\end{equation}
Dividing this trace by $Z_\beta$ gives the same result,
\begin{equation}\label{eq:thermalpropagator}
 G_{ij}\equiv G_\beta(\tau)
 =\frac{e^{-\tau}+e^{-(\beta-\tau)}}{2(1-e^{-\beta})}
 =\frac{\cosh(\beta/2-\tau)}{2\sinh(\beta/2)}.
\end{equation}
In particular, $G_{ii}=\frac12\coth(\beta/2)$, and the zero-temperature
limit at fixed $\tau$ is $e^{-\tau}/2$. The symmetry under
$\tau\mapsto\beta-\tau$ expresses thermal periodicity of the
time-ordered correlator.

The two-point function also has a probabilistic interpretation in the
loop soup of Sec.~\ref{subsec:loopsoup}. Let $e=(i,j)$ join two distinct
nonadjacent vertices of $C_L$, and let $\mathbb P_h$ denote the loop
soup law on $C_L+e$ for a positive edge weight $h$ in the common
convergence domain. In \eqref{eq:occupationPGF}, set $z_{e'}=1$ for
all $e'\ne e$. By \eqref{eq:edge2point}, the ratio of the coefficients
of $z_e^1$ and $z_e^0$ is then
\begin{equation}\label{eq:loopoccupationratio}
 \frac{\mathbb P_h(N_{\mathcal L}(e)=1)}
      {\mathbb P_h(N_{\mathcal L}(e)=0)}
 =2hG_{ij}.
\end{equation}

To obtain higher-point functions, let $E_+$ be a set of $M$ edges
$\alpha=(i_\alpha,j_\alpha)$ added between vertices of $C_L$,
with independent weights $h_\alpha$. Each kernel contributes a pair
of position operators at first order in its weight. Taking the
coefficient linear in each weight gives
\begin{equation}\label{eq:edgecorrelatordictionary}
 \coeff{h_1\cdots h_M}
 {\frac{\F_{C_L+E_+}(\qv,\bs h)}{\F_{C_L}(\qv)}}
 =2^M\left\langle\mathrm T\prod_{v\in C_L}\hat x_v^{k_v}
       \right\rangle_\beta,\qquad \sum_vk_v=2M.
\end{equation}
Here $k_v$ counts the added half-edges incident on $v$, so a loop
contributes two. To recover any thermal $2M$-point function, we pair
the $2M$ insertions and add one edge for each pair.
For example, adding edges $(1,2)$ and $(3,4)$ to $C_4$ as in
Fig.~\ref{fig:cycleprobes}(b) gives
\begin{equation}\label{eq:fourpointdictionary}
 \frac14\coeff{h_1h_2}{\frac{\F_{C_4+\{(1,2),(3,4)\}}}{\F_{C_4}}}
 =\langle\mathrm T\,\hat x_1\,\hat x_2\,\hat x_3\,\hat x_4\rangle_\beta
 =G_{12}G_{34}+G_{13}G_{24}+G_{14}G_{23}.
\end{equation}

The cycle measure is a centered Gaussian with covariance
$G=\frac12\Mu_{C_L}^{-1}$. Its source generating function is
\begin{equation}\label{eq:Wicksource}
 \left\langle\mathrm T\exp\left(\sum_jJ_j\hat x_j\right)
       \right\rangle_\beta
 =\exp\left(\frac12\sum_{i,j}J_iG_{ij}J_j\right),
\end{equation}
which gives the Wick decomposition in \eqref{eq:fourpointdictionary}
and its higher-point generalizations. In particular, the edges $(1,2)$
and $(3,4)$ in Fig.~\ref{fig:cycleprobes}(b) generate all three Wick
contractions in \eqref{eq:fourpointdictionary}. Any pairing of the same
insertions into edges gives the full time-ordered correlation function.
Odd-point functions vanish by parity.

\subsubsection*{Higher-order coefficients and Hermite polynomial correlators}

In \eqref{eq:edgecorrelatordictionary}, we took the coefficient linear
in each added edge weight. We now consider higher powers of these weights.
Using the full spectral expansion \eqref{eq:normspectral} of the
normalized Mehler kernel, we obtain
\begin{equation}\label{eq:higheredgecoefficients}
 \coeff{\prod_{\alpha\in E_+}h_\alpha^{r_\alpha}}
 {\frac{\F_{C_L+E_+}}{\F_{C_L}}}
 =\left\langle\mathrm T\prod_{\alpha\in E_+}
    f_{r_\alpha}(\hat x_{i_\alpha})\,
    f_{r_\alpha}(\hat x_{j_\alpha})\right\rangle_\beta.
\end{equation}
Thus the higher-order coefficients encode thermal correlation functions
of Hermite polynomials of the position operator. For example, suppose
we add a single edge of weight $h$ between vertices $i$ and $j$.
Using $f_2(x)=(2x^2-1)/\sqrt2$, we obtain
\begin{align}\label{eq:secondedgecoefficient}
 \coeff{h^2}{\frac{\F_{C_L+(i,j)}}{\F_{C_L}}}
 &=\langle\mathrm T\, f_2(\hat x_i)\,f_2(\hat x_j)\rangle_\beta\nn\\
 &=2\langle\mathrm T\,\hat x_i^2\,\hat x_j^2\rangle_\beta
       -G_{ii}-G_{jj}+\frac12\nn\\
 &=2\left(G_{ii}-\frac12\right)\left(G_{jj}-\frac12\right)
       +4G_{ij}^2.
\end{align}
Once the equal-time two-point functions $G_{ii}$ and $G_{jj}$ are known,
we can therefore extract the four-point function
$\langle\mathrm T\,\hat x_i^2\,\hat x_j^2\rangle_\beta$ from the coefficient
of $h^2$ for a single added edge.

More generally, the highest-degree term of $f_r(x)$ is
$2^{r/2}x^r/\sqrt{r!}$. For a single added edge,
\eqref{eq:higheredgecoefficients} therefore gives
\begin{equation}\label{eq:Hermitepowers}
 \coeff{h^r}{\frac{\F_{C_L+(i,j)}}{\F_{C_L}}}
 =\frac{2^r}{r!}\langle\mathrm T\,\hat x_i^r\,\hat x_j^r\rangle_\beta
  +\text{lower-order terms}.
\end{equation}
The lower-order terms contain at most $2r-2$ position operators in total.
Subtracting these terms and multiplying by $r!/2^r$ yields the
$2r$-point function with $r$ insertions at each of the two times.

\subsection{Internal vertices and operator insertions on a cycle}
\label{subsec:internalvertices}

In Sec.~\ref{subsec:cyclecorrelators}, we added edges between vertices of the original cycle. 
The endpoints of each added edge specified the Euclidean times of the two operator insertions. 
Suppose now that several added edges meet at a new vertex inside the cycle. 
The next natural question is how to interpret this vertex in the thermal trace.

\begin{figure}[htbp]
\centering
\begin{tikzpicture}[scale=1.2,every node/.style={font=\small}]
 \coordinate (v1) at (0,1.6);
 \coordinate (v2) at (-1.6,-.9);
 \coordinate (v3) at (1.6,-.9);
 \coordinate (v0) at (0,.05);
 \draw (v1)--node[midway,left=3pt,inner sep=0pt] {$q_1$} (v2)
            --node[midway,below=1.5pt,inner sep=0pt] {$q_2$} (v3)
            --node[midway,right=3pt,inner sep=0pt] {$q_3$} (v1);
 \draw[blue] (v0)--node[midway,right=1pt,inner sep=0pt] {$h_1$} (v1);
 \draw[blue] (v0)--node[midway,above=3pt,inner sep=0pt] {$h_2$} (v2);
 \draw[blue] (v0)--node[midway,above=3pt,inner sep=0pt] {$h_3$} (v3);
 \foreach \p in {v0,v1,v2,v3} \fill (\p) circle (1.5pt);
 \node[right,yshift=1.5pt] at (v0) {$0$};\node[above] at (v1) {$1$};
 \node[left] at (v2) {$2$};\node[right] at (v3) {$3$};
\end{tikzpicture}
\caption{The three added edges (blue) join vertex $0$ to the triangle
$C_3$ (black) to form $K_4$. Integrating over $x_0$ couples the operator
insertions at the three vertices of $C_3$.}
\label{fig:K4probe}
\end{figure}
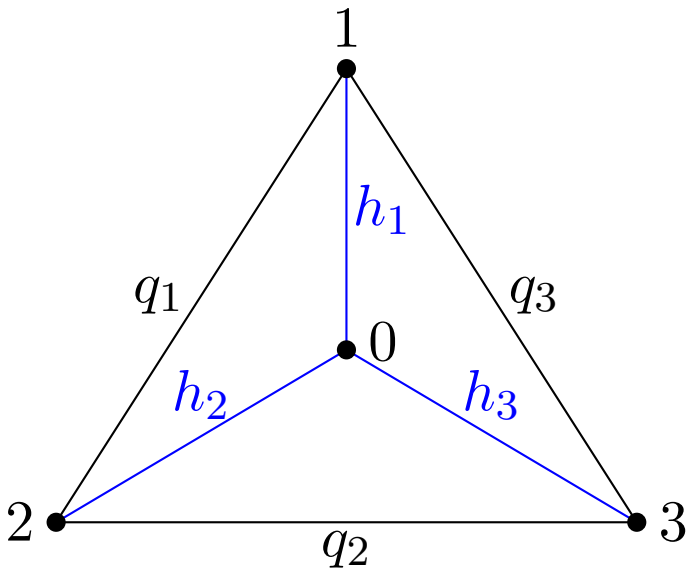

Consider the graph $K_4$ obtained by joining a new vertex $0$ to all
three vertices of the triangle $C_3$, as shown in Fig.~\ref{fig:K4probe}.
We take $C_3$ to define the thermal trace and call any vertex off
this cycle an \emph{internal vertex}. Vertices $1,2,3$ correspond to
Euclidean times $t_1,t_2,t_3$. The internal vertex $0$ has no
associated time on $C_3$.

Let $q_1,q_2,q_3$ be the weights of $(1,2),(2,3),(3,1)$, respectively,
and let $h_i$ be the weight of $(0,i)$. To see the role of vertex $0$,
we first integrate over its coordinate $y\equiv x_0$ while keeping the cycle coordinates fixed:
\begin{align}\label{eq:K4interior}
 \mathcal V_{\bs h}(x_1,x_2,x_3)
 &\equiv \int\dd\nu(y)\prod_{i=1}^3\knorm_{h_i}(y,x_i)\nn\\
 &=\sum_{n_1,n_2,n_3\geq0}
   \left(\prod_{i=1}^3h_i^{n_i}\right)
   \Tvertex^{(3)}_{n_1n_2n_3}\prod_{i=1}^3 f_{n_i}(x_i).
\end{align}
The resulting function $\mathcal V_{\bs h}(x_1,x_2,x_3)$ multiplies the
cycle integrand. By \eqref{eq:cycleinsertions}, it therefore represents
an insertion involving the position operators at three Euclidean times.
With $\beta\equiv -\log(q_1q_2q_3)$, $t_1\equiv 0$,
$t_2\equiv -\log q_1$ and $t_3\equiv -\log(q_1q_2)$, we obtain
\begin{equation}\label{eq:K4dictionary}
 \begin{aligned}
 \frac{\F_{K_4}(\qv,\bs h)}{\F_{C_3}(\qv)}
 &=\left\langle\mathrm T\,\mathcal V_{\bs h}
   (\hat x_1,\hat x_2,\hat x_3)\right\rangle_\beta\\
 &=\sum_{n_1,n_2,n_3\geq0}\left(\prod_{i=1}^3h_i^{n_i}\right)
   \,\Tvertex^{(3)}_{n_1n_2n_3}\,
   \langle\mathrm T\, f_{n_1}(\hat x_1)\,f_{n_2}(\hat x_2)\,
   f_{n_3}(\hat x_3)\rangle_\beta.
 \end{aligned}
\end{equation}
In the first line, $\mathrm T$ acts term by term after we replace
$x_i$ by $\hat x_i$ in \eqref{eq:K4interior}. The internal vertex thus
couples the insertions at $t_1,t_2,t_3$ by weighting each thermal correlator with
the local Hermite overlap $\Tvertex^{(3)}_{n_1n_2n_3}$ studied in
Sec.~\ref{subsec:fan}. For example,
$\Tvertex^{(3)}_{110}=1$, $\Tvertex^{(3)}_{111}=0$ and $\Tvertex^{(3)}_{112}=\sqrt2$
give
\begin{align}\label{eq:K4examples}
 \coeff{h_1h_2}{\frac{\F_{K_4}}{\F_{C_3}}}&=2G_{12},\nn\\
 \coeff{h_1h_2h_3}{\frac{\F_{K_4}}{\F_{C_3}}}&=0,\nn\\
 \coeff{h_1h_2h_3^2}{\frac{\F_{K_4}}{\F_{C_3}}}
 &=2\langle\mathrm T\,\hat x_1\,\hat x_2\,(2\hat x_3^2-1)\rangle_\beta\nn\\
 &=(4G_{33}-2)G_{12}+8G_{13}G_{23}.
\end{align}

Setting $h_3=0$ removes the edge $(0,3)$ since $\knorm_0(y,x_3)=1$.
Vertex $0$ then has degree two, so the semigroup property
\eqref{eq:semigroup} gives
\[
 \mathcal V_{(h_1,h_2,0)}(x_1,x_2,x_3)=\knorm_{h_1h_2}(x_1,x_2).
\]
Thus the path through vertex $0$ reduces to a single added edge of
weight $h_1h_2$ between vertices $1$ and $2$, as in
Sec.~\ref{subsec:cyclecorrelators}. In the expansion
\eqref{eq:K4interior}, the same reduction follows from the
orthonormality relation
$\Tvertex^{(3)}_{n_1n_2,0}=\delta_{n_1n_2}$.

The same reasoning applies to any finite graph attached to a cycle.
Let $I$ be its new vertices and $E_+$ its additional edges. For a
fixed assignment $\{n_e\}$ on $E_+$, we define at each cycle vertex
\begin{equation}\label{eq:boundarypolynomial}
 P_v(x)\equiv \prod_{\substack{h\in H_v\\e(h)\in E_+}}f_{n_{e(h)}}(x).
\end{equation}
If $d_u^+$ is the number of added half-edges at an internal vertex
$u$, integration over the internal coordinates yields
\begin{equation}\label{eq:internaldictionary}
 \frac{\F_{C_L\cup(I,E_+)}(\qv,\bs h)}{\F_{C_L}(\qv)}
 =\sum_{\{n_e\geq0\}}
   \left(\prod_{e\in E_+}h_e^{n_e}\right)
   \left(\prod_{u\in I}\Tvertex^{(d_u^+)}_{\{n_{e(h)}:h\in H_u\}}\right)
   \left\langle\mathrm T\prod_{v\in C_L}P_v(\hat x_v)
         \right\rangle_\beta.
\end{equation}
Empty products are one and loops contribute both half-edges. Thus the
topology of the attached graph specifies the contraction of local
Hermite overlaps with time-ordered oscillator correlators. With no
internal vertices, \eqref{eq:internaldictionary} reduces to
\eqref{eq:higheredgecoefficients}. For the three added edges in
Fig.~\ref{fig:K4probe}, it gives \eqref{eq:K4dictionary}.
Together with the fan construction, these identities exhibit explicitly
the harmonic-oscillator information contained in weighted Ihara zeta
functions.

\section{Conclusion and Discussions}\label{sec:conclusion}

We have shown that the weighted Ihara zeta function can be understood as a network of harmonic oscillators on the graph.
Each edge carries a Euclidean propagator, and the vertices couple
the oscillator states through Hermite overlaps. These overlaps allow
pairings only between distinct half-edges, thereby excluding immediate
backtracking. The sum over strand configurations reproduces the Ihara
Euler product for two independent real oscillators and its square root
for one real oscillator.
Conversely, we have shown that we can recover information about the oscillator from the edge-weight expansion of $\zeta_\Gamma(\qv)^{1/2}$. 
On fan graphs, the coefficients determine Gaussian integrals of arbitrary products of Hermite polynomials. 
On cycles with additional edges, they determine thermal position correlation functions of arbitrary order.

The construction based on a normalized heat kernel is not restricted
to the harmonic oscillator. For a quantum system with a real positive
normalized ground state $\psi_0$, one may shift the ground-state energy
to zero and define
\begin{equation}\label{eq:generalH}
 \Knorm_t^H(x,y)
 \equiv \frac{\bra x e^{-t(H-E_0)}\ket y}{\psi_0(x)\psi_0(y)},\qquad
 \dd\mu_H(x)\equiv \psi_0(x)^2\,\dd x.
\end{equation}
Whenever the required kernels, traces and sewing integrals exist,
the normalization and semigroup identities continue to hold. 

As an example, consider a free particle on a circle
(the quantum rotor) with Hamiltonian
$H\equiv -\partial_\theta^2$.
With respect to the measure $\dd\theta/(2\pi)$,
the normalized energy eigenfunctions are
$\psi_n(\theta)=e^{in\theta}$ with energies
$E_n=n^2$ for $n\in\Z$.
In particular, the ground-state wave function is
$\psi_0(\theta)=1$.

Assign a length $\ell_e>0$ to each edge $e$ and
take its Euclidean propagation time to be $t\ell_e$,
where $t>0$ is a common scale parameter.
The normalized kernel is then
\begin{equation}
 K^{\mathrm{rot}}_{t\ell_e}(\theta,\theta')
 =\sum_{n\in\Z}e^{-t\ell_en^2}\,e^{in(\theta'-\theta)}.
\end{equation}
The vertex integrals impose conservation of the integer edge momenta.
If $L$ is the vertex--edge incidence matrix and $C$ is an integer basis
of $\ker_\Z L$, the graph integral becomes
\begin{equation}\label{eq:rotortheta}
 \mathcal Z^{\mathrm{rot}}_\Gamma(t)
 =\sum_{\bs n\in\Z^{n_E}:L\bs n=0}
       e^{-t\sum_e\ell_en_e^2}
 =\sum_{\bs k\in\Z^b}e^{-t\bs k^T\mathcal Q\bs k}
 \equiv\Theta_{\mathcal Q}(t),
 \quad\mathcal Q\equiv C^T\diag(\ell_e)C,
\end{equation}
where $b\equiv n_E-n_V+1$. This is a lattice theta function. For $b\geq1$,
subtracting the zero-flow term and taking the Mellin transform gives
\begin{equation}\label{eq:epstein}
 \frac{1}{\Gamma(s)}\int_0^\infty\dd t\,t^{s-1}
       \left(\Theta_{\mathcal Q}(t)-1\right)
 =\sum_{\bs k\in\Z^b\setminus\{0\}}(\bs k^T\mathcal Q\bs k)^{-s},
 \qquad\Re s>\frac b2.
\end{equation}
The right-hand side is the Epstein zeta function. 
For $b=1$ and $\mathcal Q=(\ell)$, it reduces to $2\ell^{-s}\zeta_{\mathrm R}(2s)$,
where $\zeta_{\mathrm R}$ is the Riemann zeta function.
For a tree graph, the theta function is one and the zero-flow-subtracted
Mellin transform vanishes. This example shows that changing the
edge quantum mechanics changes the spectral structure selected by
the graph sewing.

Fermionic extensions provide another direction. A Grassmann Gaussian
on the arc space gives
\begin{equation}\label{eq:fermiondet}
 \int[\dd\bar\eta\,\dd\eta]\,
       e^{-\bar\eta(I-WQ)\eta}
 =\det(I-WQ)=\zeta_\Gamma(\qv)^{-1},
\end{equation}
where the Berezin measure is ordered so that the integral at $Q=0$
is one. This is consistent with the fermionic cycle counting in
Ref.~\cite{matsuura2025fermions}. An oscillator-kernel realization
must implement graded sewing: on a cycle an ordinary fermionic trace
is $1+Q_C$, while the supertrace is $1-Q_C$. Thus replacing a bosonic
oscillator by a fermionic one without specifying the trace and the
vertex tensors is insufficient to reproduce the inverse Ihara zeta
function. Relating the graded local tensors to the incidence-matrix
construction of Ref.~\cite{matsuura2025fermions} would clarify this
connection further.

Finally, the matrix-valued kernels associated with gauge fields offer
a route back to the KM and FKM models. Fixed unitary link variables
can be inserted into the coordinate argument of a matrix oscillator
kernel. The subsequent Haar integrals impose gauge invariance, but
their relation to half-edge tensors and vertex intertwiners requires
a separate analysis. It would be interesting to use this local
description to study gauge projection, coarse graining, and phase
transitions on general graphs. More generally, the tensor viewpoint
allows one to ask which changes of the local quantum system or the
sewing rule preserve a graph zeta structure.

\section*{Acknowledgments}

The authors would like to thank Kazutoshi Ohta and Ryo Yokokura for useful discussions. 
S.~M. thanks OpenAI for providing complimentary access through the ChatGPT for Academic Researchers program.
We used ChatGPT (OpenAI, GPT-6) and Claude (Anthropic, Fable 5.1) to assist with drafting and checking the manuscript under our direction. The authors are responsible for all content and conclusions.
The authors thank the Yukawa Institute for Theoretical Physics at Kyoto University, where this work was initiated during the YITP-W-26-08 on "Strings and Fields 2026".
This work was supported in part by a Grant-in-Aid for Scientific Research (C), JSPS KAKENHI Grant Number JP26K07070 (S.~M.).

\appendix

\section{Scalar Weighted Determinant Formula}\label{app:bass}

We derive \eqref{eq:weightedbass} with the orientation conventions
of Sec.~\ref{sec:ihara}. Let $B_s$ and $B_t$ be the $n_V\times2n_E$
source and target matrices,
\begin{equation}
 (B_s)_{va}\equiv \delta_{v,s(a)},\qquad
 (B_t)_{va}\equiv \delta_{v,t(a)}.
\end{equation}
Then
\begin{equation}
 W=B_t^TB_s-P,\qquad
 I-WQ=I+PQ-B_t^TB_sQ.
\end{equation}
Since $q_{\bar a}=q_a$, the matrices $P$ and $Q$ commute. On the
two-dimensional subspace spanned by $a,\bar a$, the matrix
$\mathcal A\equiv I+PQ$ and its inverse are
\begin{equation}
 \mathcal A\big|_e=
 \begin{pmatrix}1&q_e\\q_e&1\end{pmatrix},\qquad
 \mathcal A^{-1}\big|_e=
 \frac{1}{1-q_e^2}
 \begin{pmatrix}1&-q_e\\-q_e&1\end{pmatrix}.
\end{equation}
For $q_e^2\ne1$, the determinant lemma gives
\begin{align}
 \det(I-WQ)
 &=\det\mathcal A\,
   \det\left(I_{n_V}-B_sQ\mathcal A^{-1}B_t^T\right)\nn\\
 &=\prod_{e\in E}(1-q_e^2)
   \det\left(I_{n_V}-B_sQ\mathcal A^{-1}B_t^T\right).
\end{align}
For a non-loop edge joining $v$ and $v'$, the matrix subtracted from the
identity has off-diagonal entries $q_e/(1-q_e^2)$ and diagonal
entries $-q_e^2/(1-q_e^2)$ at each endpoint. For a loop at $v$, these
contributions combine into $2(q_e-q_e^2)/(1-q_e^2)$ in the $vv$ entry
of the subtracted matrix. Therefore
\begin{equation}
 I_{n_V}-B_sQ\mathcal A^{-1}B_t^T=\Mu(\qv),
\end{equation}
which proves \eqref{eq:weightedbass}. The apparent denominators
in this expression cancel after multiplication by
$\prod_e(1-q_e^2)$, as is clear from the finite arc determinant.

\section{Kernel Rescaling and the Functional Equation}
\label{app:functional}

For completeness, we explain the local kernel identity associated
with the functional equation on a regular graph. This also gives a
simple application of keeping the measure normalization explicit.
For independent positive edge weights on simple graphs, the corresponding
vertex rescalings are studied in Ref.~\cite{FurutaMatsuura2026}.
We consider a $(r+1)$-regular graph with $r\geq1$. In this appendix
all edges have the same weight $q$.

For two parameters $q,q'$, we match the cross term of
$\Knorm_{q'}(aX,aY)$ to that of $\Knorm_q(X,Y)$ by setting
\begin{equation}\label{eq:scalea}
 a^2\equiv \frac{q(1-q'^2)}{q'(1-q^2)}.
\end{equation}
Direct substitution in \eqref{eq:normmehler} gives
\begin{equation}\label{eq:kernelscale}
 \Knorm_{q'}(aX,aY)
 =R(q,q')\,e^{-b(q,q')(|X|^2+|Y|^2)}\,\Knorm_q(X,Y),
\end{equation}
where
\begin{equation}
 R(q,q')\equiv \frac{1-q^2}{1-q'^2},\qquad
 b(q,q')\equiv \frac{q(q'-q)}{1-q^2}.
\end{equation}
For a real positive rescaling, the probability measure transforms as
\begin{equation}\label{eq:measurescale}
 \dd\mu(aX)=a^2\, e^{(1-a^2)|X|^2}\,\dd\mu(X).
\end{equation}
At a vertex of degree $d$, the residual exponent is
\begin{equation}
 c_d\equiv 1-a^2-db(q,q').
\end{equation}
For $d=r+1$, its cancellation has the two solutions
\begin{equation}
 q'=q\qquad\text{or}\qquad q'=\frac{1}{rq}.
\end{equation}
For the second solution,
\begin{equation}
 a^2=\frac{r^2q^2-1}{r(1-q^2)},\qquad
 R(q,q')=\frac{rq^2}{a^2}.
\end{equation}
The vertex Jacobians and edge prefactors then yield the functional
equation
\begin{equation}\label{eq:functionaleq}
 \zeta_\Gamma\!\left(\frac{1}{rq}\right)
 =(rq^2)^{n_E}
 \left(\frac{r(1-q^2)}{r^2q^2-1}\right)^{n_E-n_V}
 \zeta_\Gamma(q).
\end{equation}
This is the same functional relation used in the analysis of the FKM
duality\cite{Matsuura-Ohta:duality}. It is an identity of rational
functions, with removable singularities treated by continuation.
In general the two parameters are not both in the convergence domain
of the real heat-kernel integral. The local rescaling calculation is
therefore an algebraic explanation of the prefactor and must not be
read as an equality between two divergent real integrals.

The rational identity can be checked independently without changing
an integration contour. For a regular graph,
\begin{equation}
 \Delta(q)=I-qA+rq^2I,\qquad
 \Delta\!\left(\frac{1}{rq}\right)
 =\frac{\Delta(q)}{rq^2}.
\end{equation}
Substitution into \eqref{eq:bass} gives
\eqref{eq:functionaleq}. Thus the normalized kernel reproduces
both the parameter transformation and its local measure factors,
while the determinant fixes the analytic meaning of the relation.

\bibliographystyle{unsrt}
\bibliography{refs}

\end{document}